\pdfoutput=1
\documentclass[11pt,reqno,preprint]{article}
\usepackage{jheppub,epsfig,amssymb,amsmath,mathrsfs,hyperref,epigraph}
\usepackage{dsfont}
\usepackage{multirow,bbm}
\usepackage[makeroom]{cancel}
\usepackage[dvipsnames,table,xcdraw]{xcolor}

\usepackage{amsthm}
\newtheorem{theorem}{Theorem}
\newtheorem{lemma}[theorem]{Lemma}
\newtheorem{definition}{Definition}[section]
\usepackage{fontawesome5}

\def\be{\begin{equation}}
\def\ee{\end{equation}}
\def\ba{\begin{eqnarray}}
\def\ea{\end{eqnarray}}
\newcommand{\bea}{\begin{eqnarray}}
\newcommand{\eea}{\end{eqnarray}}

\def\tr{\textrm{tr}}

\usepackage{soul}

\def\EE{\mathcal{E}}

\newcommand{\cS}{\begin{cal}S\end{cal}}

\def\blue#1{{\color{blue}#1}}
\def\green#1{{\color{green}#1}}
\def\red#1{{\color{red}#1}}

\title{Building Better Bases for the Amplitude Bootstrap}

\author[c,d]{Haotian Cao} \emailAdd{hcao39@wisc.edu}
\author[a,b]{Fran\c{c}ois Charton}\emailAdd{francois.charton@enpc.fr}
\author[c,d]{Kyle Cranmer,}\emailAdd{kyle.cranmer@wisc.edu}
\author[e]{Lance J. Dixon,}\emailAdd{lance@slac.stanford.edu}
\author[c,d]{Garrett W. Merz,}\emailAdd{garrett.merz@wisc.edu}
\author[e]{Julie Pag\`{e}s,}\emailAdd{jpages@slac.stanford.edu}
\author[f]{and Matthias Wilhelm}\emailAdd{mwilhelm@imada.sdu.dk}

\affiliation[a]{CERMICS, \'{E}cole Nationale des Ponts et Chauss\'{e}es}
\affiliation[b]{Axiom, Palo Alto, CA}
\affiliation[c]{Department of Physics, University of Wisconsin-Madison}
\affiliation[d]{Data Science Institute, University of Wisconsin-Madison}
\affiliation[e]{SLAC National Accelerator Laboratory, Stanford University}
\affiliation[f]{Center for Quantum Mathematics, Department of Mathematics and Computer Science\\
University of Southern Denmark, 5230 Odense M, Denmark}

\abstract{We discuss methods to find sparser systems of linear equations, particularly geared toward the amplitude bootstrap. In this approach, bases of polylogarithmic functions, or their symbols, are constructed iteratively in the weight (number of integrations). The matrix relating two bases at successive weights can be improved iteratively. In the cases of the three-point form factors for the operators ${\rm tr}\phi^2$ and ${\rm tr}\phi^3$ in planar ${\cal N}=4$ super-Yang-Mills theory, bases can be constructed that maintain the integrality of the matrix coefficients through weights 7 and above, which is related to the integrality of coefficients of the form factors' symbols.}

\begin{document}
\hypersetup{pageanchor=false}
\maketitle
\hypersetup{pageanchor=true}

\epigraph{{\it It's all about that Basis; no Trouble}}{M3gan L. Trainer}

\newpage

\section{Introduction}
\label{sec:intro}

In many areas in modern theoretical physics, a computational bottleneck comes from solving large systems of linear equations. 
A prominent example from precision QCD and electroweak theory is the task of reducing multi-loop Feynman integrals to master integrals via integration-by-parts (IBP) identities~\cite{Tkachov:1981wb,Chetyrkin:1981qh}
and the Laporta algorithm~\cite{Laporta:2000dsw}. The IBP system also provides coupled first-order differential equations for bases of master integrals~\cite{Gehrmann:1999as,Gehrmann:2000zt,Gehrmann:2001ck}.  While the IBP linear system is well-specified, it is infinite-dimensional because there are an infinite number of seeds for the IBP equations, and only a finite number need to be solved.  But which finite number?  And can the system be made more sparse and hence more efficient, by choosing seeds or finding paths through the space more effectively?  There have been recent attempts to optimize the IBP system, including the program {\sc Blade}~\cite{Guan:2024byi} and methods employing, or inspired by, machine learning~\cite{vonHippel:2025okr,Song:2025pwy,Zeng:2025xbh,Shih:2026jfe,Berman:2026jgq}.

Another set of physical applications of large linear algebra systems is in constructing and constraining ans\"{a}tze.
Many times, one learns about a problem and makes progress on it by making a guess, or ansatz, that should solve the problem.  The ansatz is often a linear combination of objects with generically the right properties, but then one needs to impose a large number of (linear) constraints to hone in on precisely the right combination.  For example, the Bern-Carrasco-Johansson (BCJ) linear relations~\cite{Bern:2008qj} among amplitudes and integrands associated with cubic graphs assert that it should be possible to find a particular form for the multi-loop integrand in gauge theory.  When that form is found, the corresponding gravity amplitude can be found ``for free''~\cite{Bern:2010ue}.  This approach was used to simplify the construction of three- and four-loop four-point amplitudes in ${\cal N}=4$ super-Yang-Mills (SYM) theory and in ${\cal N}=8$ supergravity, shedding light on their ultraviolet properties~\cite{Bern:2008pv,Bern:2012uf}.  However, a complete BCJ-satisfying five-loop ${\cal N}=4$ SYM integrand has not yet been found, although ones that are ``close'' do exist~\cite{Bern:2012uc,Bern:2017ucb}.  Is the absence due to a fundamental obstruction, or is it just that a complicated enough ansatz has not yet been tried, due to the limitations of solving the linear BCJ relations (with the constraints of matching all the generalized unitarity cuts)?

Another successful application of linear ans\"{a}tze is in the amplitude bootstrap for high-loop-order scattering amplitudes and form factors in planar ${\cal N}=4$ SYM~\cite{Dixon:2011pw,Dixon:2013eka,Caron-Huot:2016owq,Drummond:2014ffa,Drummond:2018caf,Caron-Huot:2019bsq,Caron-Huot:2020bkp,Dixon:2020bbt,Dixon:2022rse,Dixon:2023kop,Basso:2024hlx,He:2025tyv}.  In this approach, lower-loop examples,
for example the two-loop six-point MHV amplitude~\cite{Goncharov:2010jf}, provide information about the structure of the polylogarithmic functions likely to compose the result, also known as the {\it symbol alphabet}. Then one constructs as an ansatz a linear combination of functions with that alphabet, and imposes enough constraints to fix all the unknown coefficients in the linear combination uniquely. 
Constraints can come from many different kinds of factorization limits. For example, the pentagon operator product expansion (pentagon OPE)~\cite{Basso:2013vsa,Basso:2013aha,Basso:2014koa,Basso:2014hfa} provides an (in principle) infinite amount of boundary information near the collinear limit of amplitudes.  Some of this information is necessary to bootstrap low-point amplitudes and form factors, although simpler information tends to suffice (with enough acquired knowledge about the function space) for higher-point amplitudes~\cite{Drummond:2014ffa,Drummond:2018caf,He:2025tyv}.  

The same bootstrap strategy can be applied to form factors, which are matrix elements of a single local operator with a number of massless particles. Here the boundary information comes from the generalization of the pentagon OPE to form factors (FFOPE), for the operator ${\rm tr}\phi^2$~\cite{Sever:2020jjx,Sever:2021nsq,Sever:2021xga} as well as for ${\rm tr}\phi^3$~\cite{Basso:2023bwv}.
Currently, the maximally helicity violating (MHV) six-point amplitude is known to eight loops~\cite{Dixon:2023kop}, and was recently computed to nine loops by Anthropic using Claude~\cite{Cosmic9}, with the symbol obtained independently~\cite{He:2026zenodo}; the next-to-MHV (NMHV) six-point amplitude is known to seven loops~\cite{Dixon:2026sjg}; at symbol level, both six-point amplitudes have now been determined through ten loops~\cite{HeIrreps}; all the seven-point amplitudes are known at symbol level to five loops~\cite{He:2025tyv}; the three-point form factor of ${\rm tr}\phi^2$ is known to eight loops~\cite{Dixon:2022rse}, and at symbol level to nine loops~\cite{Cosmic9};  that of ${\rm tr}\phi^3$ is known to eight loops~\cite{Basso:2024hlx,Dixon:2026ogj}, and at symbol level to nine loops~\cite{HeIrreps}; 
 the ${\rm tr}\phi^2$ four-point form factor is known at symbol level to three loops, both for MHV~\cite{Dixon:2022xqh} (four loops to appear~\cite{DixonLi:4pt}) and for NMHV~\cite{He:2026ddp}; the ${\rm tr}\phi^3$ four-point form factor is known to two loops~\cite{Guo:2021bym}.

For the amplitude bootstrap, a certain amount of sparsification of the linear algebra comes automatically, as a consequence of the method by which the function space is constructed.  At $L$ loops in the perturbative expansion, polylogarithms of weight $2L$ are required.  The weight is the number of integrations, and it is also the number of letters in each word in the symbol of the polylogarithm.  Such functions can be constructed iteratively in the weight.  Given a set of independent basis functions at weight $(w-1)$, the iterative construction tacks each letter in the alphabet to the back of each weight $(w-1)$ function (or symbol). Then one solves a set of linear equations, such as functional integrability (the constraint that the symbol is actually the symbol of a function), which involve the $(w-1)^{\rm th}$ and $w^{\rm th}$ entries, in order to obtain the set of independent weight $w$ functions. Thus some of the linear constraints are nested according to the weight.

In some cases, such as the three-point form factors, a lot of empirical information is available about the multiple final entries.  Using this information, a {\it backspace} can be constructed iteratively, in a way that parallels the construction of the {\it frontspace} mentioned above, except that it proceeds from the back of the symbol instead of the front.  The backspaces for the three-point form factors for ${\rm tr}\phi^2$ and ${\rm tr}\phi^3$ are different, although the two form factors share a common frontspace.

After constructing both a frontspace and a backspace, the two can be glued together with a {\it sewing matrix}, which is a set of constants to be determined by solving the remaining constraints.  (The sewing matrix formalism for representing the results was described explicitly in the {\it permissive} formulation\footnote{The difference between permissive and restrictive formulations will be described below.} in ref.~\cite{Basso:2024hlx}, but it has also been used implicitly in much of the previous amplitude bootstrap literature, e.g.~in ref.~\cite{Dixon:2022rse}.) Prominent among the constraints on the sewing matrix are those of functional integrability, and other constraints involving adjacent pairs of letters.  These constraints have already been solved for all pairs lying totally in the frontspace, and all pairs lying totally in the backspace, and so the only pair-constraints that remain are those that {\it cross the seam} between the frontspace and the backspace.  In constructing the seam-crossing pair constraints, one needs a matrix (for each letter) that relates weight $(w-1)$ and weight $w$ basis elements.
The matrix depends on the two choices of basis.  Given that the weight $(w-1)$ basis was fixed in the previous step ($w-2\to w-1$), the goal is to optimize the weight $w$ basis. 
Having a sparse relation between the two consecutive bases leads to simpler, more diagonal linear equations to solve.  There can also be sewing-matrix constraints from dihedral symmetry, as well as (FF)OPE constraints involving leading discontinuities of the symbol; such constraints will also generally become more diagonal at the same time.  Given sufficient knowledge of the backspace, \textit{i.e.}~of conditions relating multiple final entries of the amplitude or form factor, the sewing-matrix formalism streamlines the linear algebra by factoring it into pieces.

However, this streamlining can be made even more efficient by choosing the frontspace and backspace bases wisely.
A remarkable feature of the three-point form factors for ${\rm tr}\phi^2$ and ${\rm tr}\phi^3$ is that the coefficients of the words in all symbols computed to date are {\it all integers}~\cite{Dixon:2022rse,Basso:2024hlx}.  This feature means that the sewing matrix, when constructed using a {\it restrictive} formulation of the frontspace and backspace, automatically has only integer entries. In the restrictive formulation, the sewing matrix represents coefficients of particular independent strings of letters for the frontspace, concatenated with the independent strings for the backspace. In the initial ansatz, each sewing-matrix element is an independent unknown.
Since the symbol coefficients are all integers, and the sewing matrix is just some subset of these coefficients, it follows that all entries in the sewing matrix must be integers.
But there are many more integer coefficients to the symbol, which leads to the \underline{conjecture}: In a suitable basis, {\it all} relations  
relating dependent strings to independent strings should {\it only} have integer entries.  

When one first obtains such relations, all the entries are rational numbers; however, typically they are not all integers.  One of the purposes of this paper is to describe a method for first removing non-integer entries, and then improving the integer entries.  The general strategy is to execute a sequence of {\it Tucker pivots}; each pivot swaps one independent string for a dependent one, and it has a simple action on a matrix relating the two sets of strings. A candidate pivot can be accepted if it brings the matrix closer to an all-integer form (by some metrics to be discussed later).  After the matrix is all integers, it is still of interest to make it sparser and with smaller value integer entries.  There is a similar set of allowed pivots that guarantee that the matrix remains all-integer, which can be used for this purpose. 
Besides pivots, we also use $k$-swaps, which exchange $k$ of the independent strings for $k$ dependent strings. They allow for faster exploration of the space of possible matrices.

Once all the relations have become all-integer, and have been optimized for a given weight in the restrictive formulation, we can construct a {\it dual permissive} basis, which also has these nice properties.

The remainder of this paper is organized as follows:  In section~\ref{sec:review} we review the coproduct formalism for connecting different weight bases to each other, and compare the permissive and restrictive formulations.  We also define the matrix $M$ which is to be optimized.  In section~\ref{sec:MDIsystem} we define pivots and $k$-swaps, and we describe in detail several algorithms for optimizing $M$.  In section~\ref{sec:results} we report how far in weight we have been able to optimize the frontspaces and backspaces for the three-point form factors. The obtained bases are provided in \href{https://github.com/AIAmplitudes/amplitude-good-bases}{\faGithub~\texttt{AIAmplitudes/amplitude-good-bases}}~\cite{GoodBasisRepo}.
In section~\ref{sec:conclusions} we conclude and discuss future directions. 
In appendix~\ref{appendix: theorem} we prove the integer restorability theorem and a formalization of the proof in Lean~4 is included as an ancillary file.

\section{Coproduct formalism review}
\label{sec:review}

Spaces of polylogarithmic functions can be characterized (up to zeta-valued constants) by their symbols~\cite{Goncharov:2010jf}.  The symbol ${\cal S}$ is the maximal iteration of a Hopf algebra that splits polylogs into a ``left'' part and a ``right'' part.  Essentially, the symbol maps a weight $w$ function $F$ into a tensor,
\begin{equation}
\label{eq:Fsymb}
    {\cal S}[F] = \sum_{i_1,i_2,\ldots, i_w} F^{a_{i_1}a_{i_2}\cdots a_{i_w}}\ 
    a_{i_1} \otimes a_{i_2} \otimes \cdots \otimes a_{i_w} \,,
\end{equation}
where $\{ a_i \} \in {\cal L}$ with ${\cal L}$ the symbol {\it alphabet}, and $F^{a_{i_1}a_{i_2}\cdots a_{i_w}}$ is a tensor of rational numbers, {\it a priori}.  The elements of the tensor product strictly speaking should be $\ln a_i$, but the ``$\ln$'' is dropped to save space.  We will save more space below by abbreviating
\begin{equation}
\label{eq:abbrev}
a_{i_1} \otimes a_{i_2} \otimes \cdots \otimes a_{i_w} \quad\Rightarrow\quad
{\tt a}_{i_1} {\tt a}_{i_2} \cdots {\tt a}_{i_w} \,.
\end{equation}

By convention, discontinuities act by clipping letters from the left side of the symbol, and derivatives act on the right.  The derivative maps to the $\{ w-1,1 \}$ component of the Hopf algebra,
\begin{equation}
\label{eq:Fderiv}
  dF = \sum_i F^{a_i}\ d\ln a_i \quad \Leftrightarrow \quad \cS[F] = \sum_i \cS[F^{a_i}] \otimes a_i \,.
\end{equation}
Similarly, the derivative of $F^{a_j}$ maps to the $\{w-2,1,1\}$ component of the Hopf algebra,
\begin{equation}
\label{eq:Fderiv2}
  dF^{a_j} = \sum_i F^{a_i, a_j}\ d\ln a_i \quad \Leftrightarrow \quad \cS[F] = \sum_{i,j} \cS[F^{a_i,a_j}] \otimes a_i \otimes a_j \,.
\end{equation}
Multi-variate functions are constrained by functional integrability, the commutativity of mixed partial derivatives, or
\begin{equation}
\label{eq:fintegr}
 d^2F = 0.
\end{equation}
By iterating the derivative~\eqref{eq:Fderiv}, and taking into account the dependence of the letters $a_i$ on the underlying variables, one obtains the integrability conditions,
\begin{equation}
\label{eq:intcond}
    \sum_{i,j} r_{ij} F^{a_i,a_j} = 0,
\end{equation}
where $r$ is an antisymmetric matrix of constants, $r_{ji} = -r_{ij}$.
The conditions~\eqref{eq:intcond} relate pairs of adjacent letters, ${\tt a}_i {\tt a}_j$.  However, there may be other conditions relating adjacent pairs, for example the Steinmann relations~\cite{Caron-Huot:2016owq,Dixon:2016nkn} and their extension to arbitrary adjacent pairs~\cite{Caron-Huot:2019bsq,Caron-Huot:2018dsv}, or cluster adjacency~\cite{Drummond:2017ssj,Drummond:2018dfd,Drummond:2018caf} (which in some cases is equivalent to the extended Steinmann relations).

To be concrete, we now specialize to the three-point form factors of the operators ${\rm tr}\phi^2$ (which is equivalent to the chiral stress energy tensor) and ${\rm tr}\phi^3$.
Both quantities lie in a polylogarithmic function space characterized by the six-letter alphabet
\begin{equation}
\label{eq:L_a}
{\cal L}_a = \{ a,b,c,d,e,f \} \,,
\end{equation}
where
\begin{align}
    &a = \sqrt{\frac{u}{vw}} \,, \quad 
    b = \sqrt{\frac{v}{wu}} \,, \quad
    c = \sqrt{\frac{w}{uv}} \,, \nonumber\\
    &d = \frac{1-u}{u} \,, \quad
    e = \frac{1-v}{v} \,, \quad
    f = \frac{1-w}{w} \,, \label{abcdef}
\end{align}
and the two independent underlying dimensionless variables are $u=s_{12}/q^2$, $v=s_{23}/q^2$, and $w = s_{31}/q^2 = 1 - u - v$.  Here $s_{ij} = (p_i+p_j)^2$ are the invariant masses of two of the three massless particles, and the operator has momentum $q=p_1+p_2+p_3$ with $q^2 = (p_1+p_2+p_3)^2 = s_{12} + s_{23} + s_{31}$.
The problem has a dihedral symmetry $D_3 \equiv S_3$ from permuting the three massless momenta, which acts on the alphabet by
\begin{align}
    \label{eq:cycle}
   {\bf cycle:}&\ \ a \to b \to c \to a, \qquad d \to e \to f \to d, \\
    \label{eq:flip}
    {\bf flip:}&\ \ a \leftrightarrow b, \qquad d \leftrightarrow e.
\end{align}

The space of functions ${\cal C}$ containing the (suitably normalized) three-point form factors was found~\cite{Dixon:2020bbt,Dixon:2022rse} to obey the twelve adjacency conditions
\begin{align}
    \label{eq:adj1}
    F^{a,d} = F^{d,a} = F^{b,e} = F^{e,b} = F^{c,f} = F^{f,c} = 0, \\
    F^{d,e} = F^{e,d} = F^{e,f} = F^{f,e} = F^{f,d} = F^{d,f} = 0,
\end{align}
which lie in two dihedral orbits.  The six antisymmetric combinations of these conditions, \textit{i.e.}~$F^{a,d}-F^{d,a} = 0$, etc., are integrability conditions.  The remaining three integrability conditions are 
\begin{align}
\label{eq:restint1}
  F^{a,b}-F^{b,a}+F^{c,b}-F^{b,c} &= 0, \\
\label{eq:restint2}
  F^{b,c}-F^{c,b}+F^{a,c}-F^{c,a} &= 0, \\
\label{eq:restint3}
F^{d,b} - F^{b,d} + F^{e,c} - F^{c,e} + F^{f,a} - F^{a,f} \ &  \\
- F^{d,c} + F^{c,d} - F^{e,a} + F^{a,e} - F^{f,b} + F^{b,f} - 2 F^{b,c} + 2 F^{c,b} &= 0.
\nonumber
\end{align}
Thus there are a total of fifteen pair constraints, which are restrictions between every adjacent pair of letters in the symbol, from beginning to end.  Or, in a permissive formulation, one can say that there are 21 independent pairs, out of the $6 \times 6 = 36$ possible pairs, because $36 - 15 = 21$.

There are also four independent constraints on adjacent triples,
\begin{equation}
\label{eq:triples}
    F^{a,a,b} + F^{a,b,b} + F^{a,c,b} = 0,
\end{equation}
and dihedral images.  There might seem to be six such constraints, but only four are independent of the pair relations. The relations~\eqref{eq:triples} hold between every adjacent triple in the symbol, from beginning to end.  

Both the pair and triple relations can be understood as a consequence of antipodal duality~\cite{Dixon:2021tdw}, which relates the ${\rm tr}\phi^2$ form factor to the MHV six-gluon amplitude.  The six-gluon amplitude obeys (extended) Steinmann adjacency relations, which map into the above form-factor relations~\cite{Dixon:2022rse}.

\renewcommand{\arraystretch}{1.25}
\begin{table}[!t]
\centering
\begin{tabular}[t]{l c c c c c c c c c}
\hline
weight $w$
& 0 & 1 & 2 & 3 & 4 &  5 &  6 &  7 
\\\hline\hline
$d^{(w)}$
& \green{1} & \green{3} & \green{9} & \green{21} & \green{48} & \green{108}
& \green{242} &  538 (\green{519}) 
\\\hline
\end{tabular}
\caption{The number of independent elements of the frontspace at weight $w$, $d^{(w)}$, for the three-point form factors of  ${\rm tr}\phi^2$ and ${\rm tr} \phi^3$. The green numbers are saturated, which means they have been found consistently from coproducts of the form factor at two consecutive loop orders.  They cannot decrease further, while the black numbers are based on building spaces from the bottom up; they can still decrease with higher-loop information. 
  The weight-$7$ dimension is now known to saturate at 519, shown in parentheses, while the value 538 is used throughout this paper.
}
\label{tab:FFfrontspace}
\end{table}

\subsection{Frontspaces}
\label{sec:frontspaces}

Cosmic Galois theory, or the coaction principle~\cite{Cartier2001,2008arXiv0805.2568A,2008arXiv0805.2569A,Brown:2015fyf,Broadhurst:1996kc,Schnetz:2013hqa,Panzer:2016snt,Schnetz:2017bko}, suggests that the left part of the coaction should be stable under increasing the loop order, for many physical problems.  This stability has been confirmed for six-gluon scattering in planar ${\cal N}=4$ SYM to high loop order~\cite{Caron-Huot:2019bsq}.
Applying the coaction principle to the three-point form factor, additional constraints on the function space ${\cal C}$ have been found empirically by taking repeated coproducts (derivatives) of the form factors that have been computed up to eight loops~\cite{Dixon:2022rse,Basso:2024hlx,Dixon:2026ogj}, and seeing how many independent symbols $d^{(w)}$ there are at weight $w$.  The results are given in table~\ref{tab:FFfrontspace}.  The number of weight 1 symbols corresponds to the first-entry conditions that forbid branch cuts in unphysical locations, and require the initial entry of any word in the symbol to belong to $\{a,b,c\}$.  There is another aspect to the branch-cut condition, which holds at arbitrary depth in the symbol~\cite{Dixon:2020bbt}:
\begin{equation}
    F^{1-u}(1,v,w)|_{v,w\to0} = 0\,,
\end{equation}
which can be translated as $F^d|_{c\to \frac1b, d\to 0,e \to \frac ab, f\to ab  } = 0$ in the other alphabet.
The dimensions $d^{(w)}$ are a little smaller than what one would get by imposing the branch-cut, pair and triple relations.  For example, at weight 4, one would expect 51 independent symbols from these considerations, but only \green{48} are found in the space of coproducts of the high-loop form factors.  Similarly, given 48 symbols at weight 4 and the other constraints, one would expect 246 symbols at weight 6, but only \green{242} are found.

The coaction principle implies that for any weight $w$ function $F^{(w)}$, taking the weight $\{w-1,1\}$ part of the coaction, $\Delta_{w-1,1} F^{(w)}$, should leave one in the weight $(w-1)$ space, that is, it should give a linear combination of the $d^{(w-1)}$ symbols.\footnote{We abuse notation slightly and use $F$ for a generic function in the polylogarithm space, as well as for (an element of) the frontspace.  To distinguish them, in the latter case, we show the weight explicitly, as $F^{(w)}$.}  
The linear combination is specified by a {\it three-index tensor} $T^j_{ik}$ for each weight $w$, defined by 
\begin{equation}
\label{eq:Tpermissive}
 F^{(w),\, a_j}_k = \sum_{i=1}^{d^{(w-1)}} T^{(w)\, j}_{ik} F_i^{(w-1)} \,,
\end{equation}
where $F_k^{(w)}$ denotes the $k^{\rm th}$ element of the weight $w$ basis, $F_k^{(w),\,a_j}$ refers to taking its $\{w-1,1\}$ coaction by clipping the letter $a_j$ off the back of its symbol (setting all terms to zero that do not end in $a_j$), and the sum on $i$ on the right-hand side is over the weight $(w-1)$ basis.  The three-index tensor has dimensionality $d^{(w-1)} \times 6 \times d^{(w)}$ (for indices $i\times j \times k$).  We would like to make $T^{(w)\ j}_{ik}$ as sparse and integer-valued as possible, through as high a weight $w$ as possible.

For the three-point form factor, the weight 1 frontspace is given by the 3 allowed first entries,
\be
F^{(1)} = \{{\tt a},\ {\tt b},\ {\tt c} \} \,.
\label{frontF1}
\ee
The weight 2 frontspace has dimension 9 and its basis elements are
\be
F^{(2)} = \{ {\tt aa},\ {\tt bb},\ {\tt cc},\
{\tt bc+cb},\ {\tt ca+ac},\ {\tt ab+ba},\
{\tt bd+cd},\ {\tt ce+ae},\ {\tt af+bf} \} \,.
\label{frontF2}
\ee
In ref.~\cite{Basso:2024hlx}, frontspace bases in this {\it permissive} formulation were given up to weight 3 in the text and up to weight 6 in an ancillary file.  In this paper we will find improved frontspaces, which differ from those in ref.~\cite{Basso:2024hlx} past weight 2.

\subsection{Restrictive formulation}
\label{sec:restrictive}

We introduce the {\it restrictive} formulation of the problem. Instead of providing all of the allowed symbols, we will list the independent strings of letters. The coefficients of these strings are sufficient to specify uniquely the linear combination of permissive basis elements.
We will also list the {\it relations} between string coefficients that are necessary to determine the coefficients of all strings.
At weight 1, the independent strings are
\begin{equation}
    \tilde{F}^{(1)} = \{{\tt a},\ {\tt b},\ {\tt c} \} \,,
\label{frontF1r}
\end{equation}
and the relations are 
\begin{equation}
R[F^{(1)}] = \{ \underline{\tt d}=0,\ 
\underline{\tt e}=0,\ \underline{\tt f}=0 \}. 
\end{equation}
The underline notation means ``take the coefficient of'' the given string.  Thus there is a pairing between the restrictive and permissive bases,
\begin{equation}
\label{eq:dualbasis}
    \langle \tilde{F}^{(w)}_i |  F^{(w)}_j \rangle = \text{[coefficient of string $i$ in the symbol\ of $F^{(w)}_j$]} = \delta_{ij} \,,
\end{equation}
where the last equality is the statement that the bases are {\it dual}.
From Eqs.~\eqref{frontF1} and \eqref{frontF1r}, we see that $F^{(1)}$ and $\tilde{F}^{(1)}$ are dual to each other, because 
$\langle {\tt a} | {\tt a} \rangle = 1$, $\langle {\tt a} | {\tt b} \rangle = 0$, etc.

Similarly, at weight 2 the basis dual to \eqref{frontF2} is
\begin{equation}
   \tilde{F}^{(2)} = \{ {\tt aa},\ 
   {\tt bb},\ {\tt cc},\ {\tt bc},\ {\tt ca},\ {\tt ab},\ {\tt bd},\ {\tt ce},\ {\tt af} \}.
\label{frontF2r}
\end{equation}
We split the relations accompanying this basis into three zero relations, 
\begin{equation}
\label{iR2z}
R_0[F^{(2)}] = \{ \underline{\tt ad} = 0,\ \underline{\tt be} = 0,\ \underline{\tt cf} = 0 \}
\end{equation}
and six nonzero relations,
\begin{equation}
R_\emptyset[F^{(2)}] = \label{iR2nz}
\{ \underline{\tt cb} = \underline{\tt bc},\  \underline{\tt ac} = \underline{\tt ca},\  \underline{\tt ba} = \underline{\tt ab},\ 
\underline{\tt cd} = \underline{\tt bd},\  \underline{\tt ae} = \underline{\tt ce},\   \underline{\tt bf} = \underline{\tt af} \} \,,
\end{equation}
so that
\begin{equation}
R[F^{(2)}] = R_0[F^{(2)}] \cup R_\emptyset[F^{(2)}] \,.
\end{equation}
We use the same notation at every weight and for the backspaces.
Notice that the weight 1 relations are already incorporated at weight 2, because we only append the six letters to the three independent strings~\eqref{frontF1r}. In other words, $R[F^{(1)}]$ is assumed to also hold for any string ${\tt X}$ following the relation,
\begin{equation}
\underline{\tt dX}=0,\ 
\underline{\tt eX}=0,\ \underline{\tt fX}=0 
\,. 
\end{equation}

Given $d^{(w-1)}$ independent strings at weight $(w-1)$, we append all the letters of the alphabet to all of the strings to obtain $6 \times d^{(w-1)}$ possible strings.  However, there are only $d^{(w)}$ independent strings at weight $w$, so there are $6 d^{(w-1)} - d^{(w)}$ independent relations to enforce at weight $w$.  These relations have the form,
\begin{equation}
\label{eq:Trestrictive}
 \tilde{F}_i^{(w-1)} \otimes {\tt a}_j = \sum_{k=1}^{d^{(w)}} \tilde{T}^{(w)\, j}_{ik} \tilde{F}_k^{(w)} \,.
\end{equation}
Now we wish to show that the three-index tensor $\tilde{T}_{ik}^j$ for the restrictive formulation is the same as the $T_{ik}^j$ encountered in the permissive formulation, when the permissive and restrictive bases are dual to each other.  We evaluate Eq.~\eqref{eq:Tpermissive} by acting on the left with $\langle \tilde{F}_{i'}^{(w-1)}|$.  The weight $(w-1)$ version of the basis duality~\eqref{eq:dualbasis} picks out the $i'$ term in the sum on the right-hand side of Eq.~\eqref{eq:Tpermissive}, and implies that
\begin{equation}
\label{eq:Tpermmatrixelement}
    \langle \tilde{F}_{i'}^{(w-1)}| F^{(w),\, a_j}_k \rangle = T^{(w)\, j}_{i'k} \,.
\end{equation}
Similarly, we can apply both sides of Eq.~\eqref{eq:Trestrictive} to the permissive basis element $|F_{k'}^{(w)}\rangle$, to obtain 
\begin{equation}
\label{eq:Trestmatrixelement}
    \langle \tilde{F}_i^{(w-1)} \otimes {\tt a}_j | F^{(w)}_{k'} \rangle = \tilde{T}^{(w)\, j}_{ik'} \,.
\end{equation}
Appending a specific letter on the lower-weight frontspace, \textit{i.e.} 
the  $\langle\cdots \otimes 
{\tt a}_j|
$ operation, selects only those terms in $F_{k'}^{(w)}$ that end in ${\tt a}_j$; thus it is equivalent to taking the $a_j$ coproduct of $F_{k'}^{(w)}$, as in Eq.~\eqref{eq:Tpermmatrixelement}.
Setting $i' \to i$ and $k' \to k$, we see that the matrix elements~\eqref{eq:Tpermmatrixelement} and \eqref{eq:Trestmatrixelement} are the same.
That is,
\begin{equation}
\label{eq:Tequal}
\tilde{T}^{(w)\, j}_{ik} = T^{(w)\, j}_{ik} \,,
\end{equation}
whenever the respective bases are dual.

\subsection{Backspaces}
\label{sec:backspace}

Often there are also constraints on the back of the symbol, corresponding to constraints on the derivatives of the form factor or amplitude.  For example, from dual superconformal invariance one can derive the $\bar{Q}$ equation~\cite{Bullimore:2011kg,Caron-Huot:2011dec}, which for MHV amplitudes in planar ${\cal N}=4$ SYM leads to a {\it final-entry} condition that heavily constrains the space of functions.  There are similar constraints on next-to-MHV (NMHV) amplitudes, although they couple the final entries of the symbols of the transcendental functions to the ($R$-invariant) rational prefactors~\cite{Dixon:2015iva,Drummond:2018caf,He:2025tyv}. Recently, a $\bar{Q}$ equation for form factors has been proposed~\cite{He:2026vhy}.

The backspace bases at weight $w$ are built from those at weight $w-1$ by prepending letters instead of appending them.  In the restrictive formulation, the analog of Eq.~\eqref{eq:Trestrictive} is
\begin{equation}
\label{eq:TBrestrictive}
{\tt a}_j \otimes \tilde{B}_{i}^{(w-1)}
= \sum_{k=1}^{d_B^{(w)}} T^{(w)\, j}_{B,\,ik}\, \tilde{B}_{k}^{(w)} \,,
\end{equation}
where $B$ stands for either backspace below, and $d_B^{(w)}$ for its dimension.

\subsubsection{${\rm tr}\phi^2$ backspace}
\label{sec:backspace2}

Constraints on the back of the symbol may also be found empirically. For the three-point form factor of ${\rm tr}\phi^2$, the space of {\it multiple} final-entries was analyzed and found to stabilize with the loop order up to at least weight 7, resulting in the dimensions $d^{(w)}_{\phi^2}$ shown in the first line of table~\ref{tab:FFbackspace}.  Later, antipodal duality~\cite{Dixon:2021tdw} was discovered between the three-point form factor of ${\rm tr}\phi^2$ and the MHV six-point amplitude.
The antipode reverses the order of letters in all words in the symbol, which means that it maps the frontspace of the MHV six-point amplitude (also known as hexagon functions~\cite{Dixon:2013eka}) to the backspace of the ${\rm tr}\phi^2$ form factor.  However, the mapping only holds on the so-called parity-preserving surface ($\Delta=0$), where all of the parity-odd functions vanish.  (A few parity-even functions also vanish on $\Delta = 0$, but only starting at weight 12~\cite{Caron-Huot:2019vjl,Dixon:2023kop}.)
Removing the parity-odd hexagon functions, and all beyond-the-symbol functions, results in the dimensionality shown in the first line of table~\ref{tab:FFbackspace} through weight 7.
At weight 8 and beyond, it was found that one can remove a few more functions using a constraint that a particular limit of the functions contains no irreducible multiple zeta values~\cite{Caron-Huot:2019bsq}.  The weight 8 number, \blue{279}, then agrees with the number of independent $\{8,1,1,1,1,1,1,1,1\}$ coproducts of the 8-loop form factor, $\EE^{(8)}$.  Beyond weight 8, additional reductions to the dimensions $d^{(w)}_{\phi^2}$ may be identified with the aid of high-loop form factors.

\renewcommand{\arraystretch}{1.25}
\begin{table}[!t]
\centering
\begin{tabular}[t]{l c c c c c c c c c c c}
\hline\hline
weight $w$
& 0 & 1 & 2 & 3 & 4 &  5 &  6 &  7 &  8 & 9 & 10
\\\hline
$d_{\phi^2}^{(w)}$ &\blue{1} & \blue{3} & \blue{6} &  \blue{12} & \blue{24} & \blue{45} & \blue{85} & \blue{155} & \blue{279} & 490 (\blue{487}) &  854 (\blue{839})
\\\hline
$d_{\phi^3}^{(w)}$ &\blue{1} & \blue{2} & \blue{6} &  \blue{13} & \blue{29} & \blue{57} & \blue{112} & \blue{206} & \red{375} & - & - 
\\\hline\hline
\end{tabular}
\caption{The number of independent elements of the backspaces for the three-point form factors of ${\rm tr}\phi^2$ and ${\rm tr}\phi^3$.  
The blue numbers are saturated, \textit{i.e.}~they are identical at two consecutive loop orders and should not decrease further. The red number is not officially saturated yet but likely final, while the black numbers are unsaturated. For ${\rm tr}\phi^2$ at weights 9 and 10, the dimensions are now known to saturate at 487 and 839, shown in parentheses, while the values 490 and 854 are used throughout this paper.  For ${\rm tr}\phi^3$ the weight 9 and 10 numbers are not yet saturated and are not studied in this paper.
}
\label{tab:FFbackspace}
\end{table}

Besides the dimensions in table~\ref{tab:FFbackspace}, one learns the set of {\it multi-final entry relations} that govern the back of the symbol.  Many examples of such relations were given in refs.~\cite{Dixon:2022rse,Basso:2024hlx}.  These relations are the analog in the backspace of the restrictive formulation of the frontspace. 

We call the weight-$w$ ${\rm tr}\phi^2$ backspaces $B_{\phi^2}^{(w)}$. A set of bases for them through weight 7 was given in ref.~\cite{Basso:2024hlx}.  Here we will use a different set of bases.  At weight 1 it is the same,
\be
B_{\phi^2}^{(1)} = \{ {\tt d},\ {\tt e},\ {\tt f} \} \,.
\label{backB1}
\ee
At weight 2 it only differs by a simple permutation,
\be
B_{\phi^2}^{(2)} = \{ {\tt dd},\ {\tt ee},\ {\tt ff},\ 
{\tt bd+bf},\ {\tt cd+ce},\ {\tt ae+af} \} \,,
\label{backB2}
\ee
while at weight 3 the new basis is
\bea
B_{\phi^2}^{(3)} &=& \{ 
{\tt aae+aaf},\ {\tt bbd+bbf},\ {\tt ccd+cce},\ 
{\tt dbd+dbf+bdd-bff},\
\nonumber\\  &&\hskip0cm\null
{\tt dce+dcd+cdd-cee},\
{\tt ddd},\ 
{\tt eaf+eae+aee-aff},\
{\tt ecd+ece+cee-cdd},\
\nonumber\\  &&\hskip0cm\null
{\tt eee},\ 
{\tt fae+faf+aff-aee},\
{\tt fbd+fbf+bff-bdd},\ {\tt fff} \} \,.
\label{backB3}
\eea
These bases are dual to the following restrictive bases and relations at weight 1,
\begin{equation}
\label{backB1r}
    \tilde{B}_{\phi^2}^{(1)} = \{ {\tt d},{\tt e}, {\tt f} \} \,, 
\end{equation}
\begin{equation}
\label{RB1}
R[B_{\phi^2}^{(1)}] = \{ \underline{\tt a} = 0,\ \underline{\tt b} = 0,\ \underline{\tt c} = 0 \},
\end{equation}
at weight 2,
\begin{equation}
\label{backB2r}
\tilde{B}_{\phi^2}^{(2)} = \{ {\tt dd},\  {\tt ee},\ {\tt ff},\
{\tt bd},\ {\tt ce},\ {\tt af} \} \,,
\end{equation}
\begin{equation}
\label{RB2z}
R_0[B_{\phi^2}^{(2)}] = \{ \underline{\tt ad} = 0,\  \underline{\tt be} = 0,\  \underline{\tt cf} = 0,\  \underline{\tt ed} = 0,\  \underline{\tt fe} = 0,\  \underline{\tt df} = 0,\ 
\underline{\tt fd} = 0,\  \underline{\tt de} = 0,\  \underline{\tt ef} = 0 \} \,,
\end{equation}
\begin{equation}
\label{RB2nz}
R_\emptyset[B_{\phi^2}^{(2)}] = \{ 
\underline{\tt bf} = \underline{\tt bd},\
\underline{\tt cd} = \underline{\tt ce},\ \underline{\tt ae} = \underline{\tt af}
\} \,,
\end{equation}
and at weight 3,
\begin{equation}
\label{backB3r}
    \tilde{B}^{(3)}_{\phi^2} = 
\{ {\tt aaf},\ {\tt bbd},\ {\tt cce},\ {\tt dbd},\ {\tt dce},\ {\tt ddd},\
{\tt eaf},\ {\tt ece},\ {\tt eee},\ {\tt faf},\ {\tt fbd},\ {\tt fff} \} \,,
\end{equation}
\begin{align}
R_0[B_{\phi^2}^{(3)}] = \{
\underline{\tt add} = 0,\ \underline{\tt bee} = 0,\ \underline{\tt cff} = 0,\
\underline{\tt edd} = 0,\ \underline{\tt fee} = 0,\ \underline{\tt dff} = 0, \nonumber\\
\underline{\tt fdd} = 0,\ \underline{\tt dee} = 0,\ \underline{\tt eff} = 0,\ 
\underline{\tt ebd} = 0,\ \underline{\tt fce} = 0,\ \underline{\tt daf} = 0, \nonumber\\
\underline{\tt abd} = 0,\ \underline{\tt cbd} = 0,\ \underline{\tt bce} = 0,\
\underline{\tt ace} = 0,\ \underline{\tt caf} = 0,\ \underline{\tt baf} = 0 \} \,,
\label{RB3z}
\end{align}
\begin{align}
R_\emptyset[B_{\phi^2}^{(3)}] = \{ 
\underline{\tt aee} = \underline{\tt eaf}-\underline{\tt faf},\ 
\underline{\tt aff} = -\underline{\tt eaf}+\underline{\tt faf},\
\underline{\tt bdd} = -\underline{\tt fbd}+\underline{\tt dbd}, \nonumber\\ 
\underline{\tt bff} = \underline{\tt fbd}-\underline{\tt dbd},\
\underline{\tt cdd} = \underline{\tt dce}-\underline{\tt ece},\ 
\underline{\tt cee} = -\underline{\tt dce}+\underline{\tt ece} \} \,.
\label{RB3nz}
\end{align}
%

\subsubsection{${\rm tr}\phi^3$ backspace}
\label{sec:backspace3}

The three-point form factor for ${\rm tr}\phi^3$ was computed through 6 loops~\cite{Basso:2024hlx}, allowing the dimensions $d^{(w)}_{\phi^3}$ in the second line of table~\ref{tab:FFbackspace} to be determined through weight 6.  Since then, the computation of $\EE_{3,3}^{(L)}$ has been pushed to $L=8$ loops~
\cite{Dixon:2026ogj}, which provides the dimensions through weight 8.  The ${\rm tr}\phi^3$ backspaces, which we call here $B_{\phi^3}^{(w)}$, were given in an ancillary file to ref.~\cite{Basso:2024hlx} through weight 5.  

Here we will use a different basis, and we will just give weights 1 and 2 in the text:
\begin{equation}
B^{(1)}_{\phi^3} = \{ {\tt a} - {\tt c},\ 
{\tt b} - {\tt c} \} \,,
\label{back3B1}
\end{equation}
\begin{align}
B_{\phi^3}^{(2)} &= \{ 
{\tt cc}-{\tt ca}-{\tt ac}+{\tt aa},\
{\tt db}-{\tt dc}+{\tt ab}-{\tt ac}-{\tt cb}+{\tt cc},
\nonumber\\ 
&\hskip0.7cm 
{\tt ab}+{\tt ba}-{\tt bc}-{\tt cb}+2 \, {\tt cc}-{\tt ca}-{\tt ac},\ 
{\tt bb}-{\tt bc}-{\tt cb}+{\tt cc},
\nonumber\\ 
&\hskip0.7cm
-{\tt ab}+{\tt cb}-{\tt cc}-{\tt ec}+{\tt ea}+{\tt ac},\ 
{\tt ab}+{\tt cc}-{\tt ac}+{\tt fa}-{\tt fb}-{\tt cb}
\} \,.
\label{back3B2}
\end{align}
These bases are dual to the following restrictive bases and relations at weight 1,
\begin{equation}
\label{back3B1r}
    \tilde{B}_{\phi^3}^{(1)} = \{ \tt a,\tt b \} \,, 
\end{equation}
\begin{align}
\label{R3B1z}
R_0[B_{\phi^3}^{(1)}] &= \{ \underline{\tt d} = 0,\ \underline{\tt e} = 0,\ \underline{\tt f} = 0 \}, \\
\label{R3B1nz}
R_\emptyset[B_{\phi^3}^{(1)}] &= \{ \underline{\tt c} = - \underline{\tt a} - \underline{\tt b} \}, 
\end{align}
and at weight 2,
\begin{equation}
\label{back3B2r}
        \tilde{B}_{\phi^3}^{(2)} = \{ {\tt aa},\ {\tt db},\ {\tt ba},\ {\tt bb},\ {\tt ea},\ {\tt fa}  \} \,, 
\end{equation}
\begin{align}
\label{R3B2z}
R_0[B_{\phi^3}^{(2)}] &= \{ \underline{\tt da} = 0,\ \underline{\tt eb} = 0 \} \,,
\\
R_\emptyset[B_{\phi^3}^{(2)}]&= \{ 
\underline{\tt ab} = \underline{\tt db}+\underline{\tt ba}-\underline{\tt ea}+\underline{\tt fa},\ 
\underline{\tt ca} = -\underline{\tt aa}-\underline{\tt ba},
\nonumber\\
&\hskip0.7cm
\underline{\tt cb} = -\underline{\tt db}-\underline{\tt ba}-\underline{\tt bb}+\underline{\tt ea}-\underline{\tt fa},\ \underline{\tt fb} = -\underline{\tt fa} \} \,. 
\label{R3B2nz}
\end{align}
%

\subsection{Characterizing the relations}
\label{sec:charrels}

Next we characterize the relations between dependent and independent strings in the restrictive formulation.  We start with the three-point form factor frontspace ${\cal C}$, but the analysis is identical for the two backspaces as well. The total number of frontspace strings at weight $w$ is 6 times the previous dimension $d^{(w-1)}$. Of these strings, $n_0^{(w)}$ are set to {\it zero} by the relations $R_0[F^{(w)}]$,
\begin{equation}
\label{eq:n0def}
  n_0^{(w)} = |R_0[F^{(w)}] | \,.
\end{equation}
Also, $n_m^{(w)}$ of the independent strings are {\it mandatory} to include because they do not appear in any of the relations.  The number of independent strings remaining, after removing the mandatory ones, is $n_i^{(w)}$. The number of nonzero relations is also the number of dependent strings, 
\begin{equation}
\label{eq:nddef}
n_d^{(w)} = | R_\emptyset[F^{(w)}]| \,.
\end{equation}
The various dimensions obey the sum rules 
\begin{align} 
6 d^{(w-1)} &= d^{(w)} + n_r^{(w)} \,, \\
  d^{(w)} = n_i^{(w)} + n_m^{(w)} \,,& \qquad 
  n_r^{(w)} = n_d^{(w)} + n_0^{(w)} \,,
\end{align}  
where $d^{(w)}$ is the dimension of the frontspace basis at weight $w$, and $n_r^{(w)}$ is the total number of relations at weight $w$, nonzero and zero together.
Table~\ref{tab:irelstable} provides these numbers for the frontspace ${\cal C}$.   While $d^{(w)}$ and $n_r^{(w)}$ are independent of the choice of basis, the number of mandatory $n_m^{(w)}$ and zero strings $n_0^{(w)}$ do depend on the basis chosen at weight $(w-1)$.

\renewcommand{\arraystretch}{1.25}
\begin{table}[!t]
\centering
\begin{tabular}[t]{c c c c c c c c}
\hline\hline
weight $w$ & $6 \times d^{(w-1)}$
& $n_d^{(w)}$ & $n_i^{(w)}$ & $n_m^{(w)}$ & $n_0^{(w)}$ & $d^{(w)} = n_i^{(w)} + n_m^{(w)} $ & $n_r^{(w)} = n_d^{(w)} + n_0^{(w)}$
\\ \hline\hline
1  &  6   &   0   &   0   &   3   &   3   &   3  &   3
\\ \hline
2 &  18   &   6   &    6  &   3   &   3   &   9  &   9  
\\ \hline
3 &  54   &  15   &    15 &   6   &  18  &   21  &  33  
\\ \hline
4 & 126   &  39   &   39  &   9   &  39  &   48  &  78 
\\ \hline
5 & 288   &  88   &   96  &  12   &  92  &  108  & 180
\\ \hline
6 & 648  &  202   &  221  &  21   & 204  &  242  & 406 
\\ \hline
7 & 1452  &  440  &  502  &  36   & 474  &  538  & 914 \\\hline\hline
\end{tabular}
\caption{Properties of the restrictive-formulation frontspace bases $\tilde{F}^{(w)}$ and relations $R_0[F^{(w)}]$ and $R_\emptyset[F^{(w)}]$ at weight $w$, through weight 7. The various quantities are defined in the text.}
\label{tab:irelstable}
\end{table}

The $n_d^{(w)} + n_i^{(w)}$ strings are subject to $n_d^{(w)}$ linear relations,\footnote{For brevity, we omit the $(w)$ superscript on $D$, $M$ and $I$.}
\begin{equation}
\label{DMI}
  D_k = \sum_{l=1}^{n_i^{(w)}} M_{kl} I_l, \qquad k = 1,2,\ldots, n_d^{(w)}.
\end{equation}
The nontrivial parts of the three-index tensor $T^{(w)\, j}_{ik}$ are given by the matrix $M$, which has dimension 
 $n_d^{(w)} \times n_i^{(w)}$. We can flatten $\tilde{F}_i^{(w-1)} \otimes 
  {\tt a}_j
 $ into $C_K=(\{Q\},\{I\},\{D\},\{Z\})$ where $\{Q\}$ are the $n_m^{(w)}$ mandatory elements, which do not appear in $R[F^{(w)}]$, $\{I\}$ the $n_i^{(w)}$ independent elements, $\{D\}$ the $n_d^{(w)}$ dependent elements, and $\{Z\}$ the $n_0^{(w)}$ zero elements, set to zero by $ R_0[F^{(w)}]$, and take $\tilde{F}_l^{(w)}=(\{Q\},\{I\})$, to write the three-index tensor as
\begin{equation}
C_K = \sum _{l=1}^{d^{(w)}}T^{(w)}_{Kl} \tilde{F_l}^{(w)}\quad
\text{with}\quad 
    T^{(w)}_{Kl} = \begin{pmatrix}
        \mathds{1} & 0 \\
        0  & \mathds{1}\\
        0 & M \\
        0 & 0
    \end{pmatrix}
\label{eq:2indextensor}
\end{equation}
where $K$ represents the bi-index $i,j$ from Eq.~\eqref{eq:Trestrictive}.
Thus, optimizing $M$ is the same as optimizing the three-index tensor. 

We will discuss methods for optimizing $M$ in section~\ref{sec:MDIsystem}.  Let us just note here that the sparsity properties of $M$ mean that most choices of a set of $n_i^{(w)}$ as the independent strings are not allowed.  For example, at weight 2, the six relations~\eqref{iR2nz} imply that there are only $2^6 = 64$ choices for $\tilde{F}^{(2)}$, because each of the 6 relations contains 2 terms.  That is, one can solve $\underline{\tt cb} = \underline{\tt bc}$ or in the reverse direction $\underline{\tt bc} = \underline{\tt cb}$, and similarly for the other 5 relations. In contrast, the {\it naive} number of ways of partitioning the variables into dependent and independent is ${n_d^{(w)} + n_i^{(w)} \choose n_i^{(w)}} = {12\choose6} = 924$.

The tables analogous to table~\ref{tab:irelstable} for the two backspaces are given as tables~\ref{tab:f2relstable} and \ref{tab:f3relstable}.

\renewcommand{\arraystretch}{1.25}
\begin{table}[!t]
\centering
\begin{tabular}[t]{c c c c c c c c}
\hline\hline
weight $w$ & $6 \times d_{\phi^2}^{(w-1)}$
& $n_d^{(w)}$ & $n_i^{(w)}$ & $n_m^{(w)}$ & $n_0^{(w)}$ & $d_{\phi^2}^{(w)} = n_i^{(w)} + n_m^{(w)} $ & $n_r^{(w)} = n_d^{(w)} + n_0^{(w)}$
\\ \hline\hline
1  &  6   &   0   &   0   &   3   &   3   &   3  &   3
\\ \hline
2 &  18   &   3   &    3  &   3   &   9   &   6  &  12  
\\ \hline
3 &  36   &   6   &    6 &   6   &  18  &   12  &  24  
\\ \hline
4 &  72   &  12   &   18  &  6   &  36  &   24  &  48 
\\ \hline
5 & 144   &  39   &   36  &  9   &  60  &   45  &  99
\\ \hline
6 & 270  &   74   &   73  &  12   & 111  &  85  &  185 
\\ \hline
7 & 510  &   156   &  137  &  18   & 199  &  155  &  355 
\\ \hline
8 & 930  &   288   &  258  &  21   &  363  &  279  &  651 
\\ \hline
9 & 1674  &   613   &  449  &  41   &  571  &  490  &  1184 
\\ \hline
10 & 2940  &  1118  &  809  &  45   &  968  &  854  &  2086 
\\\hline\hline
\end{tabular}
\caption{Same as table~\ref{tab:irelstable} but for the restrictive formulation basis of the ${\rm tr} \phi^2$ backspace. We suppress the ``$\phi^2$'' in some places for brevity.}
\label{tab:f2relstable}
\end{table}

\renewcommand{\arraystretch}{1.25}
\begin{table}[!t]
\centering
\begin{tabular}[t]{c c c c c c c c}
\hline\hline
weight $w$ & $6 \times d_{\phi^3}^{(w-1)}$
& $n_d^{(w)}$ & $n_i^{(w)}$ & $n_m^{(w)}$ & $n_0^{(w)}$ & $d_{\phi^3}^{(w)} = n_i^{(w)} + n_m^{(w)} $ & $n_r^{(w)} = n_d^{(w)} + n_0^{(w)}$
\\ \hline\hline
1  &  6   &   1   &   2   &   0   &   3   &   2  &   4
\\ \hline
2 &  12   &   4   &    6  &   0   &   2   &   6  &  6  
\\ \hline
3 &  36   &  11   &   13  &   0   &  12  &   13  &  23  
\\ \hline
4 &  78   &  21   &   29  &   0   &  28  &   29  &  49 
\\ \hline
5 & 174   &  64   &   57  &   0   &  53  &   57  & 117
\\ \hline
6 & 342  &  123   &   112  &  0   & 107  &  112  &  230 
\\ \hline
7 & 672  &  250   &  206  &  0   &  216  &  206  &  466 
\\ \hline
8 & 1236  &  463   & 375  &  0   &  398  &  375  &  861 
\\\hline\hline
\end{tabular}
\caption{Same as table~\ref{tab:irelstable} but for the restrictive formulation basis of the ${\rm tr} \phi^3$ backspace. We suppress the ``$\phi^3$'' in some places for brevity.  Notice that the number of mandatory elements, $n_m^{(w)}$, is always zero, so that $n_i^{(w)} = d_{\phi^3}^{(w)}$.}
\label{tab:f3relstable}
\end{table}

\subsection{Sewing matrix}
\label{sec:sewingmatrix}

Before turning to the optimization of the matrices $M$ at each weight $w$, we discuss how to construct an $L$ loop amplitude or form factor, given the bases for the frontspace $F$ and backspace $B$, using a {\it sewing matrix}.  This matrix was defined explicitly in ref.~\cite{Basso:2024hlx}, but it was implicit in earlier bootstrap work.  In order to avoid confusion with the matrix $M$, 
here we will use $c_{ij}$ to denote the sewing matrix.

As mentioned earlier, the form factors for ${\rm tr}\phi^2$ and ${\rm tr}\phi^3$, whose finite parts are called $\EE^{(L)}$ and $\EE_{3,3}^{(L)}$, respectively, share the same frontspace ${\cal C}$ (whose permissive-formulation bases are denoted by $F^{(w)}$), but they have different backspaces, with bases $B_{\phi^2}^{(w')}$ and $B_{\phi^3}^{(w')}$.
The sewing matrix is defined by the decomposition of the form factor,
\bea
{\cal S}[\EE^{(L)}] &=& \sum_{i,j} F_i^{(w)} c_{ij}^{(w,w')} B_{\phi^2\,j}^{(w')} \,,
\label{Sewphi2}\\
{\cal S}[\EE_{3,3}^{(L)}]
&=& \sum_{i,j} F_i^{(w)} \hat{c}_{ij}^{(w,w')} B_{\phi^3\,j}^{(w')} \,.
\label{Sewphi3}
\eea
The meaning of the ``multiplication'' of symbol words in $F$ with symbol words in $B$ is just concatenation of the strings of letters.
In this paper, we will restrict ourselves to the case  where $w' = 2L-w$. Then the matrix elements $c_{ij}^{(w,2L-w)}$ are rational numbers, not symbols.

The rational numbers $c_{ij}^{(w,2L-w)}$ depend on the bases used for the front- and back-spaces.  We would like to find bases where they are all integers, as well as the coefficients of all symbol terms in both frontspace bases $F^{(w)}$ and backspace bases $B_{\phi^2}^{(w')}$ and $B_{\phi^3}^{(w')}$. 
In ref.~\cite{Basso:2024hlx} it was conjectured that this integrality could be accomplished by choosing the integral bases carefully, for any $L$ and $w$.
In the permissive formulation, integrality of the
frontspace and backspace bases can be accomplished simply by rescaling the bases by multiplying them by the least common denominator of all their coefficients.  But this rescaling will typically make the sewing matrix non-integer, since the symbols~\eqref{Sewphi2} and \eqref{Sewphi3} must be invariant under the rescaling.

In contrast, an all-integer sewing matrix is {\it guaranteed} by choosing a basis dual to the restrictive formulation. That is because all the symbols seen to date have only integer coefficients, and the sewing matrix in the restrictive formulation amounts to just selecting a small subset of these coefficients, namely the coefficients of the $d^{(w)} \times d_{\phi^k}^{(2L-w)}$ concatenations of the independent frontspace and backspace strings.
However, it is not guaranteed that the symbols for all elements of the frontspace and backspace bases will have only integer coefficients -- unless the matrix $M$ defined in Eq.~\eqref{DMI} is all integer as well.  In that case, the coefficients of all other strings are related to the independent ones by multiplying by integer matrices, so the frontspace and backspace are all integers.   

Moreover, when the $M_{ij}$ are integer, the constraints on the sewing matrix, such as dihedral invariance and pair relations, involve only integer coefficients as they stand, lending the problem a very Diophantine flavor.
As an example, consider the adjacency condition $F^{a,d}=0$ in Eq.~\eqref{eq:adj1}, applied across the seam, where ${\tt a}$ is the last letter of the frontspace string and ${\tt d}$ is the first letter of the backspace string.  The coefficient of the string $\tilde{F}_i^{(w-1)} \otimes 
{\tt a} \otimes {\tt d} 
\otimes \tilde{B}_j^{(2L-w-1)}$ in ${\cal S}[\EE^{(L)}]$ must vanish.  Reducing its front half with Eq.~\eqref{eq:Trestrictive} and its back half with Eq.~\eqref{eq:TBrestrictive}, and recalling that $c_{kl}^{(w,2L-w)}$ is the coefficient of $\tilde{F}_k^{(w)} \otimes \tilde{B}_l^{(2L-w)}$, we obtain
\begin{equation}
\label{eq:adseam}
\sum_{k=1}^{d^{(w)}} \sum_{l=1}^{d_B^{(2L-w)}}
T^{(w)\, a}_{ik}\ c^{(w,2L-w)}_{kl}\ T^{(2L-w)\, d}_{B,\,jl} = 0 \,,
\end{equation}
for all $i = 1,\ldots,d^{(w-1)}$ and $j = 1,\ldots,d_B^{(2L-w-1)}$, with $B=B_{\phi^2}$. 
By Eq.~\eqref{eq:2indextensor}, the entries of the two tensors are $0$, $1$, or entries of the matrices $M$ for the frontspace at weight $w$ and the backspace at weight $2L-w$,
so the seam-crossing conditions are sparse, integer linear equations for the sewing matrix whenever these matrices are sparse and integer.

In summary, the two keys to finding an all-integer representation in the sewing matrix formalism are: a) switch from the permissive to the restrictive formulation, and b) try to make the matrix $M$, defined in Eq.~\eqref{DMI}, have all integer entries, as we discuss in the next section.

\section{Integer restoration and matrix optimization}
\label{sec:MDIsystem}

The mathematical problem, to be solved at each weight $w$, has two stages:
\begin{enumerate}
    \item \textit{Integer restoration}: Given a set of  candidate strings $\{D\} \cup \{I\}$, and a particular partition into dependent  ($\{D\}$) and independent ($\{I\}$) strings obeying the linear relations~\eqref{DMI}, where $M$ is specified and initially contains rational numbers, find another partition in which the new $M'$ has only integer entries, $M_{ij}'\in\mathbb{Z}$.
    \item \textit{Further optimization}: 
    Improve this integer matrix $M'$ on one or more of the objectives defined below, such as sparsity.
\end{enumerate}
Next, we define a set of actions, describe a necessary and sufficient condition for restorability, define a set of objectives, and then discuss the algorithms designed for  basis optimization.

\subsection{Actions}
 \paragraph{Basic move}
 
 The basic move through the space of possible partitions into $\{D\}$ and $\{I\}$ is the $(i,j)$ \textit{Tucker pivot}, referred to simply as pivot in the following~\cite{tucker1960combinatorial}. This move exchanges exactly one dependent string $D_i$ for one independent string $I_j$, such that
 \begin{equation}
     I_j'=D_i\, \quad
     \text{and}
     \quad
     D_i'=I_j\,.
 \end{equation}
 It is only allowed when $M_{ij}\neq 0$.
The pivot operation comes simply from solving the equation $D_i = \sum_l M_{il} I_l$ for $I_j$.  It takes $M \to M'$, where
\begin{align}
 M'_{ij} &= \frac{1}{M_{ij}} \,, \label{pivot1} \\
 M'_{il} &= -\frac{M_{il}}{M_{ij}} \,, \qquad l \neq j, \label{pivot2} \\
 M'_{kj} &= \frac{M_{kj}}{M_{ij}} \,, \ \qquad k \neq i, \label{pivot3} \\
 M'_{kl} &= M_{kl} - \frac{M_{kj}M_{il}}{M_{ij}} \,, \ \qquad k \neq i,\ l \neq j. \label{pivot4}
\end{align} 
Three nested types of pivots will be useful below:
\begin{itemize}
\item a \textit{primitive pivot}, on an entry $M_{ij} = \pm 1/d$ with $d \in \mathbb Z^+ $, \textit{i.e.}~$1/M_{ij}\in\mathbb{Z}$.  
It introduces no new prime factors into the denominators of $M$;
\item a \textit{unit pivot}, on an entry $M_{ij} = \pm 1$;
\item a \textit{free move}, a unit pivot whose row and column contain no non-integer entries, so that the denominators of $M$ do not change.
\end{itemize}
For $M\in\mathbb{Z}$ the three types coincide.

 \paragraph{$k$-swap move} 

A second type of move is the $k$-swap
which exchanges
$k$ dependent strings $D_{i_1},\dots,D_{i_k}$ 
for $k$ independent strings
$I_{j_1},\dots, I_{j_k}$ 
in a single step. To see its action, let us define the matrix $G$, a block of the matrix in Eq.~\eqref{eq:2indextensor}, as
\begin{equation}
\begin{pmatrix} I \\ D \end{pmatrix} = G\, I,
\qquad
G = \begin{pmatrix}  \mathrm{\mathds{1}}_{n_i} \\ M \end{pmatrix}.
\end{equation}
$G$ has dimension $(n_i+n_d) \times n_i$.  A change of basis corresponds to picking a set $S$ of $n_i$ elements in $(I, D)$ as being the new basis. The new independent and dependent elements relate to the old ones as
\begin{equation}
    I' = G_S I \,, \qquad D' = G_{S^c} I\,,
\end{equation}
where $G_S$ selects the rows of $G$ in common with $S$ and $G_{S^c}$ the complementary ones. The choice is a valid $k$-swap move when $G_S$ is invertible.
The new matrix $M'=M_S$ relating dependents to independents, according to $D' = M_S I'$, is 
\begin{equation}
M_S = G_{S^c}\, G_S^{-1}\,.
\end{equation}
A pivot (basic move) corresponds to $k=1$ and a set $S$ with only one element outside of $I$, while a $k$-swap replaces $k$ of them at once.

\subsection{Restorability and deficiency}
How do we know if there exists a change of basis $I \to I'$ that would convert a rational $M$ into an $M'$ with only integer elements? Indeed, it is easy to construct example systems where this is not possible. We have found a necessary and sufficient condition for the rational matrix $M$ to be restorable to integers, which we will now describe.
Let $s$ be the smallest positive integer to clear all denominators in $G$, such that ${G_{\rm int}=sG}$ with $G_{\rm int}$ an integer matrix. Notice that this rescaling cancels in ${(G_{\rm int})_{S^c}(G_{\rm int})_S^{-1}=M_S}$.
Also, let $\Delta_{n_i}(G_{\mathrm{int}})$ be the greatest common divisor of all the $n_i \times n_i$ minors of $G_{\mathrm{int}}$. 
We can prove that
\begin{equation}
(M_S)_{kl}  \in \mathbb{Z} ~~\forall k,l
\quad 
\Leftrightarrow
\quad
\left|\det (G_{\mathrm{int}})_S \right| = \Delta_{n_i}(G_{\mathrm{int}})\,,
\label{eq:intrest}
\end{equation}
where $(M_S)_{kl}$ are the entries of the resulting matrix.
Integer restoration is therefore possible if and only if 
at least one basis choice $S$ satisfies the criterion \eqref{eq:intrest}.  
Both the criterion~\eqref{eq:intrest} and the resulting existence statement are proven in appendix~\ref{appendix: theorem}, and the proof has been formalized in Lean~4 using an agentic AI workflow. 
That such a basis exists for the matrices $G$ encountered in these bootstrap problems is the conjecture of section~\ref{sec:intro}.

The criterion~\eqref{eq:intrest} also gives a measure of how far a basis is from an integer form.  We define the \textit{deficiency} of a basis $S$ as
\begin{equation}
\label{eq:psdeficiency}
    p_S = \frac{\left| \det (G_{\mathrm{int}})_S \right|}{\Delta_{n_i}(G_{\mathrm{int}})} \,.
\end{equation}
Since $\Delta_{n_i}(G_{\mathrm{int}})$ divides every maximal minor, $p_S$ is a positive integer, and by Eq.~\eqref{eq:intrest} the matrix $M_S$ is integer if and only if $p_S = 1$.  At the initial basis $S_0$, where $G_{S_0} = \mathds{1}_{n_i}$, the deficiency is $p_{S_0} = s^{n_i}/\Delta_{n_i}(G_{\rm int})$. 


Evaluated directly from its definition, $\Delta_{n_i}(G_{\mathrm{int}})$, and also $p_{S_0}$, is expensive to calculate because it requires the determinants of all $n_i\times n_i$ minors, the number of which grows combinatorially.  This is not needed in practice.  First, to know whether a candidate $S$ will help {\it reduce} the deficiency, it is enough to compute the change in $p_S$, which is given by the determinant of a small $k\times k$ matrix, as we describe below.  Second, when the only remaining denominators are $2$, $p_S$ itself can be obtained from a rank modulo $2$, as we show in section~\ref{sec:clw}.

Consider a $k$-swap, let $K$ be the $k\times k$ submatrix of $M$ whose rows correspond to the dependent strings entering the new basis, and whose columns correspond to the independent strings leaving it.  After reordering rows and columns, $G_{S}$ is block upper triangular with diagonal blocks $K$ and $\mathds{1}_{n_i-k}$.  Hence
\begin{equation}
\bigl|\det(G_{\mathrm{int}})_S\bigr| = s^{n_i-k}\, |\det (sK)| = s^{n_i}\, |\det K| \,,
\end{equation}
and dividing by $\Delta_{n_i}(G_{\mathrm{int}})$ gives
\begin{equation}
\label{eq:pSkswap}
p_S = |\det K| \, p_{S_0} \,.
\end{equation}
That is, a $k$-swap multiplies the deficiency by $|\det K|$.  The same holds starting from any basis, with $K$ taken from the current matrix. In principle, whether the swap lowers the deficiency is decided by a single $k \times k$ determinant $|\det K| < 1$ without computing $\Delta_{n_i}(G_{\rm int})$ or applying the move. For an already integer matrix, the condition to remain integer is $|\det K| = 1$.


In the case of a pivot (a basic move with $k=1$), $K = M_{ij}$ the pivot entry, so it multiplies $p_S$ by $|M_{ij}|$. Note, a primitive pivot divides $p_S$ by its denominator, and a unit pivot leaves $p_S$ unchanged. Rather than obtaining $p_S=1$ in one $k$-swap move, we can aim to reduce it one pivot at a time, using primitive pivots or a few $k$-swap moves.

\subsection{Optimization objectives}

In the first stage of the problem, when $M_{kl} \notin \mathbb{Z}$, we write the rational numbers in lowest terms, with integer numerators $n_{kl} \in \mathbb Z$ and denominators $d_{kl} \in \mathbb Z^+$, 
\begin{equation}
    M_{kl} = \frac{n_{kl}}{d_{kl}} \, ,
\end{equation}
so that $d_{kl}=1$ if  and only if $M_{kl}\in\mathbb{Z}$, and we try to minimize the following quantities:
\begin{align} 
O_\text{non-int} &=\sum_{k,l} (1-\delta_{d_{kl},1})\,,
\label{O_ni}
\\
O_{\text{den},\alpha} &= \sum_{k,l} ( d_{kl} - 1 )^\alpha \,, \quad \alpha \in \{ 2, 1 \},
\label{O_D} \\
O_\text{num-den} &= \sum_{k,l} |n_{kl} | ( d_{kl} - 1 ) \,,
\label{O_ND}
\end{align}
where $\delta_{d_{kl},1}$ is equal to $1$ if $d_{kl}=1$ and $0$ otherwise.
All these quantities vanish if we have achieved $M_{kl}\in\mathbb{Z}$.
The deficiency $p_S$ of Eq.~\eqref{eq:psdeficiency} is another measure of the distance to an integer basis.  It is not a sum over entries, but it changes in a simple way under pivots, and we use it to guide the search in section~\ref{sec:clw}.

In the second stage, we minimize
\begin{align}
O_\text{non-zero} &=
\sum_{k,l} (1-\delta_{n_{kl},0}) \,,
\label{O_nz} \\
O_{M,\alpha} &=
\sum_{k,l} | M_{kl} |^\alpha \,, \quad \alpha \in \{ 2, 1 \},
\label{O_M} \\
O_{\max} &= \max_{k,l} | M_{kl} |  \,,
\label{O_max}
\end{align}
where $\delta_{n_{kl},0}$ is equal to $1$ if $n_{kl}=0$ and $0$ otherwise.
These quantities can also be used in the first stage, but the first-stage quantities~\eqref{O_ni},~\eqref{O_D} and \eqref{O_ND} are irrelevant for the second stage, as they vanish identically when $M\in\mathbb{Z}$.
A larger $\alpha$ makes a quantity finer-grained -- that is, it can take a larger range of discrete values -- which helps the optimization algorithm not to get stuck.

Another objective one can consider minimizing, for the frontspace problem, is
\begin{equation}
 O_a = \text{[number of strings in $\{I\}$ ending with $\tt \{a,b,c\}$].}
 \label{O_a}
 \end{equation}
 For the backspaces a similar $O_a$ can be used, where ``ending'' should be replaced by ``starting''.   The ``reward'' for minimizing $O_a$ comes at the next weight, because the adjacency conditions are more restrictive for the letters $\tt \{d,e,f\}$ than for $\tt \{a,b,c\}$. For example, $\tt d$ can only be next to $\tt b$, $\tt c$, and $\tt d$, while $\tt a$ can be next to $\tt a$, $\tt b$, $\tt c$, $\tt e$, and $\tt f$.  
 Minimizing the number of strings ending in $\tt \{a,b,c\}$ implies more zero relations and fewer nonzero relations at the next weight, \textit{i.e.}~it reduces the number of nontrivial equations, $n_d^{(w+1)} = |R_\emptyset[F^{(w+1)}]|$.

In the first stage, integer restoration, the natural quantity to minimize is $O_\text{non-int}$.  As we will see, however, minimizing it alone can leave the search stuck in a local minimum before $M$ is fully integer. The algorithms below escape local minima either by temporarily switching to another objective or by random kicks.  In the second stage, the main goal is sparsity, with small entries as a secondary goal, so the primary objectives are $O_\text{non-zero}$ and $O_{\max}$.  Here too, optimizing a secondary objective for a while can lead to better final values of the primary ones.  For each algorithm below, we specify which objectives are prioritized at which point of the optimization.

\subsection{Optimization algorithms}

\subsubsection{Pivot search}

The most straightforward way to improve a basis is a greedy search with pivots that each improves a specific objective. 
In its first version, the \textit{raster scan} visits all the nonzero entries of $M$, row by row, left to right, and top to bottom. It computes $M'$ for the $(i,j)$ pivot using Eqs.~\eqref{pivot1}--\eqref{pivot4}, accepts the first pivot that lowers the current objective, such as $O_\text{num-den}$, and then restarts from the first entry of the updated matrix. In a second version, we scan all possible pivots of $M$ and apply the one that improves the current objective the most. In both versions, it is useful to rotate between 2 or 3 different objectives. The rotation can be done manually, or in an organized manner as in the cycling algorithms below.

Clearly, it is best to use a primitive pivot $(i,j)$ such that $1/M_{ij} \in \mathbb{Z}$, \textit{i.e.} with $|n_{ij}|=1$, as this is the most likely to clear out denominators in $M$. 
Typically, the initial $M$ will contain several different primes in the denominators, but the larger primes will not occur very often.  To remove such a prime, one can pivot (perhaps repeatedly) on an entry $(i,j)$  that is not primitive, \textit{i.e.}~$|n_{ij}|\neq 1$,  
but where $d_{ij}$ contains the prime to be removed and $n_{ij}$ contains only smaller primes.
Once a prime is gone from the denominators of $M$, it will never reappear, as long as we do not pivot on an entry with that prime in the numerator.  In particular, once $M\in\mathbb{Z}$,
unit pivots 
will preserve the integrality.

While any valid basis can always be reached from any other by a finite sequence of pivots (by basis exchange, as formalized in the Lean~4 ancillary file), restricting to unit pivots does not guarantee exploration of the entire space of integer solutions. There are simple examples (not from the actual good-basis problem) where one integer matrix cannot be reached from another via unit pivots without leaving $\mathbb{Z}$. Moreover, greedy pivots can get trapped in local minima behind worse intermediate states. This motivates the search with $k$-swap moves used below.  

\begin{figure}
    \centering
    \includegraphics[width=0.9\linewidth]{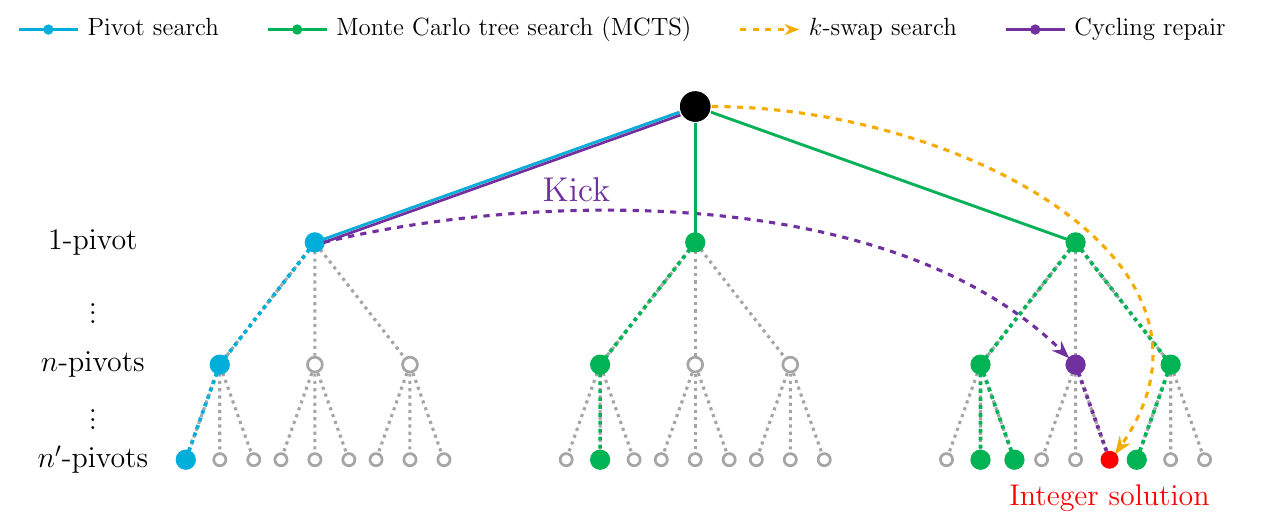}
    \caption{Illustration of the search for an integer $M$ via pivot search, Monte Carlo tree search, $k$-swap search and cycling repair. Each node represents a basis and each (dashed) line corresponds to a (multiple) pivot(s). The branches are built from all possible trajectories. Each trajectory is made up of $\ell$ pivots at level $\ell$. A kick is a set of random pivots used to escape local minima.}
    \label{fig:tree_figure}
\end{figure}

We can visualize the pivot searches as the tree shown in Fig.~\ref{fig:tree_figure}.  The root is the initial basis, and each node at level $\ell$ is a basis obtained after $\ell$ pivots.  Each node has about $b$ children, where the branching factor $b$ is the number of allowed pivots, \textit{i.e.} the number of nonzero entries of $M$.  The greedy search follows a single path, taking at each step either the first pivot that improves the objective (the raster scan) or the one that improves it the most.  Each step costs at most $b$ trial pivots, so reaching level $\ell$ costs $\mathcal{O}(b\,\ell)$.  However, because the greedy search only accepts pivots that improve the objective immediately, it can miss integer solutions that lie behind worse intermediate states, such as the one marked in red.

To explore other paths, we also tried Monte Carlo tree search (MCTS)~\cite{1777826.1777833}, which samples many paths from the root.  The basis at the end of each path is scored with an objective, every node along the path records the average score of the samples that passed through it, and new samples favor nodes with good averages.  MCTS builds only the part of the tree that it samples.  But the full tree has about $b^\ell$ nodes at level $\ell$, and when the scores give little guidance, finding a solution reliably requires visiting a sizable fraction of them, at a cost of $\mathcal{O}(b^\ell)$ pivots. 

Overall, both the greedy pivot search and MCTS are limited by the computational cost of performing a full pivot, which updates the whole matrix $M$ and therefore grows with the weight.  The greedy search is cheap but gets stuck in the local minima described above. MCTS can escape them, but the number of pivots it needs grows exponentially with the level.

\subsubsection{$k$-swap search}

In the $k$-swap search, we look for a $k \times k$ block $K$ of the current matrix $M$ whose swap restores integrality in a single move, or preserves integrality if already present. From Eq.~\eqref{eq:pSkswap}, the target is $|\det K| = 1/p_S$.
A $k$-swap move, equivalent to a sequence of $k$ pivots at once, is judged only by the basis it produces.
The $k$-swap search algorithm allows us to look beyond good pivots without the high cost of a full matrix update for each individual pivot.  
Unlike MCTS, it does not sample paths at random, but enumerates the candidate $k \times k$ blocks exhaustively. Since the $k$-swap move gives the same basis in whichever order the $k$ pivots are applied, each basis is examined only once.  

To find a good block $K$ within $M$, we build it one column at a time, and then one row at a time.
Let $s$ be the smallest positive integer that clears the denominators of $M$, so that $sK$ is an integer matrix and the target becomes $|\det (sK)| = s^k/p_S$.
A valid block only exists if $p_S$ divides $s^k$, which sets the smallest useful $k$.
For each prime $p$, let $c_p$ be the exponent of $p$ in $s^k/p_S$, so that the determinant of a valid block contains exactly $c_p$ factors of $p$.
The search is pruned using the fact that if a $k \times k$ integer matrix has rank $\rho$ modulo a prime $p$, its determinant is divisible by $p^{k-\rho}$. 
Since the rank $\rho$ modulo $p$ guarantees at least $k-\rho$ such factors, we can discard any candidate for which $k-\rho > c_p$. 
Equivalently, the rank of $sK$ must be at least $k-c_p$ modulo $p$. Since each added column raises the rank by at most one, a set of $j$ columns whose rank is below $j-c_p$ modulo $p$ can never reach $k-c_p$, and it is discarded together with every block containing it.
Only the surviving blocks have their determinant computed exactly.

In the tree of Fig.~\ref{fig:tree_figure}, pivot searches face about $b^\ell$ nodes at level $\ell$, each requiring a full update of the $n_d \times n_i$ matrix $M$. The $k$-swap search instead examines every basis, or node, at level $k$ directly. These nodes depend only on which $k$ rows and $k$ columns are exchanged, not on the order of the pivots, so there are at most $\binom{n_d}{k}\binom{n_i}{k} \approx (n_d n_i)^k/(k!)^2$ of them. (We assume that $k\ll n_d, n_i$.) Each node is tested with a $k \times k$ determinant, computed by Gaussian elimination in $\mathcal{O}(k^3)$ exact integer operations rather than by pivots costing $\mathcal{O}(n_d n_i)$ per node. Finding a single $k$-swap that restores integrality is therefore hard: the total cost, of order $k^3 (n_d n_i)^k /(k!)^2$,  grows combinatorially with $k$. It becomes too expensive for larger matrices, where the required $k$ can be large. This motivates the cycling algorithms below.

\subsubsection{Cycling algorithms}
 
\begin{figure}
    \centering
\includegraphics
{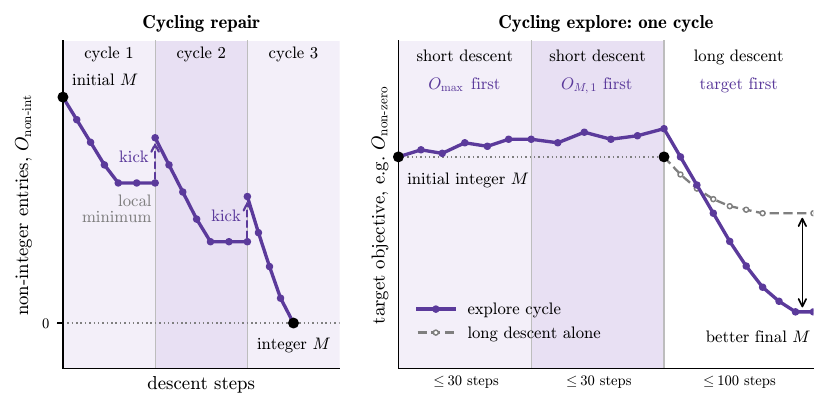}
    \caption{The minimization of the objectives in the two stages of the cycling algorithms. During the first stage, a cycle in cycling repair consists of a descent and kick. During the second stage, a cycle in cycling explore consists of two short descents followed by a long descent.}
    \label{fig:cycling}
\end{figure}

 The cycling algorithms repeat cycles of descent steps and kicks or objective changes, combining single pivots with the reach of the $k$-swap search. Instead of enumerating $k$-swap moves at large $k$, they compose many moves with small $k$, taken from random sampling of pivots or from the $k$-swap search, so that the exponent in the cost $(n_d n_i)^k$ of a move stays small, while many such moves together can reach a good basis that would otherwise require a single $k$-swap move with large $k$.  When no candidate move improves the objective, the search continues from a basis perturbed by a kick in the first stage, or under a different objective in the second stage, so that a basis that is stuck under one objective can still move under another.
\\
The cycling algorithms are separated into two stages:
\begin{enumerate}
    \item \textit{cycling repair}, 
    for integer restoration,
\item\textit{cycling explore}, 
for further optimization.
\end{enumerate}
They are illustrated in Fig.~\ref{fig:cycling} and explained in detail below.

\paragraph{Cycling repair.} In the first stage, each \textit{cycle} consists of \textit{descent steps}, which lower the objective $O_\text{non-int}$, followed by a \textit{kick step}. When $O_\text{non-int}=0$, $M$ is integer, and we call it \textit{repaired}. The descent steps could in principle lower other objectives such as $O_{\text{den},\alpha}$ or $O_{\text{num-den}}$ and rotate among them, but this stage uses only $O_\text{non-int}$. An illustration of the cycling repair algorithm is shown in Fig.~\ref{fig:tree_figure}.

In each descent step, candidate pivots from the rows and columns of $M$ containing non-integer entries are sampled: $n_1$ pivots, $n_2$ 2-swaps and $n_3$ 3-swaps. 
Only the sampled move with the best objective score is applied. In case of a tie, the move with the smaller $k$ is preferred. We then resample from the updated matrix.

The descent step is repeated until no sampled move improves the objective, which means it has reached a local minimum. A kick step then applies $k$ pivots that are allowed to worsen $O_\text{non-int}$, in order to escape the basin of attraction for the local minimum. The kick step rotates through four strategies, one per \textit{cycle}. A \emph{random walk} applies 10 randomly chosen pivots. An \emph{uphill walk} applies 10 pivots that worsen the objective by a bounded amount. A \emph{support shuffle} applies 10 pivots that change which rows and columns of $M$ contain non-integer entries regardless of the objectives.
Empirically, the most effective kick is the \emph{large-$k$ shuffle}, a random $k$-swap move with $k \approx 10$--$20$. Unlike the $k$-swap search, it imposes no condition on the determinant. Among $50$ random candidates, it keeps the one that changes the set of rows and columns containing non-integer entries most. It is effective because a kick of 1--3 pivots is usually undone by the next descent step, returning to the basin of attraction, whereas a $k$-swap with $k \gg 3$ cannot be reversed this way. Throughout, we keep the best $M$ found so far, and stop when it has not improved for a set number of cycles.

The cycling repair often stalls when $2$ is the only denominator left in $M$. 
This case is addressed by the algorithm in section~\ref{sec:clw}.

\paragraph{Cycling explore.} In the second stage, \textit{cycling explore} runs cycles of descent steps, with no kicks. 
Starting from an integer $M$, it uses a version of the $k$-swap search with $k \le 4$ and $|\det K| = 1$, which keeps $M$ integer. 
At each step, it generates many candidate blocks $K$ for each value of $k$. Most candidates are rejected by two cheap tests before the determinant is computed: (i) the entries of every row and column of $K$ must have greatest common divisor $1$, since a common factor would divide the determinant, and (ii) $K$ must have full rank modulo $2$ and $3$.

Integer matrices are compared by $O_\text{non-zero}$, $O_{\max}$, $O_{M,1}$, $O_{M,2}$, and $O_a$ in a fixed priority order. Each explore cycle has a \textit{target} objective and runs three descents using different priority orders: two short descents (at most $30$ descent steps each) that each put a different non-target objective first and the target last, followed by a long descent (at most $100$ descent steps) with the target first.
This allows a better exploration of the candidate space, leading to a better final $M$ than the long descent alone. 

The objectives compete against each other, and no single basis can be found (except at very low weights) that is best on all objectives. We therefore record every integer basis found and keep their \textit{Pareto frontier}.  A point is on the Pareto frontier if no other point has been found that is at least as good in all objectives and better in at least one.
New runs are then started from the frontier points with a different objective.

\subsubsection{Cash-in, Look-ahead, and Walk}
\label{sec:clw}

\begin{figure}
    \centering \includegraphics[width=0.9\linewidth]{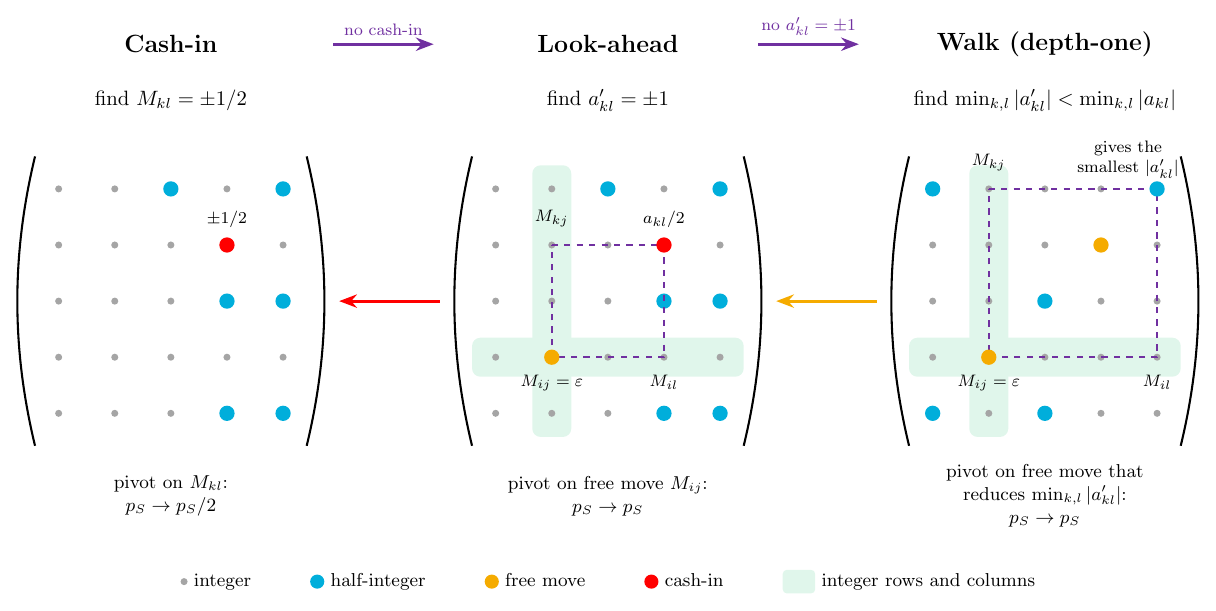}
    \caption{Illustration of the Cash-in, Look-ahead, and Walk algorithm. Cash-in brings the matrix $M$ closer to integer, while Look-ahead and Walk are used to create a cash-in entry.}
    \label{fig:clw_figure}
\end{figure}

The Cash-in, Look-ahead, and Walk algorithm is used only for the integer restoration stage, and specifically when the only denominator left in $M$ is $2$. This is where the cycling repair algorithm often stalls: the non-integer entries can be removed only by pivots on entries $\pm 1/2$, which are rare, so almost every pivot leaves $O_\text{non-int}$ unchanged or increases it. Guided by the deficiency $p_S$ of Eq.~\eqref{eq:psdeficiency}, which is obtained directly as described below without evaluating any minors, the Cash-in, Look-ahead, and Walk algorithm provides an efficient way to reach integer restoration. This algorithm is illustrated in Fig.~\ref{fig:clw_figure}. 

We define the mask matrix $M^{\mathrm{mask}} = (2M) \bmod 2$ so that each non-integer entry is $1$ and each other entry is $0$. If this mask has rank $\rho$ modulo $2$, then $p_S = 2^{\rho}$. Therefore, $\rho$ counts the halvings needed, which are pivots that halve $p_S$. 
Since $p_S$ is invariant under free moves, we can search among them without getting further away from integer bases. 

When $M$ contains only integers and half-integers, every non-integer entry has the form 
\begin{equation}
    M_{kl} = \frac{a_{kl}}{2}\,,
\end{equation}
with $a_{kl}$ odd. 

We use only two kinds of pivots, free moves and pivots on $\pm 1/2$ entries (cash-ins), because both keep every entry of $M$ integer or half-integer. Any other pivot can reintroduce larger denominators.
 Every non-integer entry $M_{kl}$ lies outside the row $i$ and column $j$ of a free move on $M_{ij} = \pm1 \equiv \varepsilon$, and by Eq.~\eqref{pivot4} it changes to
\begin{equation} \label{a_kl}
    M'_{kl} = M_{kl} - \varepsilon M_{kj} M_{il}, 
    \qquad
    a'_{kl} = a_{kl} - 2\varepsilon M_{kj} M_{il}\,.
\end{equation}
Since $M_{kj}$ and $M_{il}$ are integers by the definition of a free move, integer entries remain integers and half-integer entries remain half-integers. We can predict each updated non-integer entry $a_{kl}^\prime$ from only two entries of $M$ ($M_{kj}$ and $M_{il}$).  If there are relatively few non-integer entries, this computation is much cheaper than performing the full pivot calculation including all the integer entries. We can then score a free move by how it changes the numerators of just the non-integer entries in the matrix with the two metrics
\begin{equation}
\label{min|a|}
    \text{min}_{\text{odd}} \equiv \min_{k,l;\ a_{kl}\text{ odd}} |a'_{kl}| \,  \qquad \text{and} \qquad \text{abs}_{\text{odd}} \equiv \sum_{k,l;\ a_{kl}\text{ odd}} |a'_{kl}|\,.
\end{equation}

\paragraph{Cash-in.}  A \textit{cash-in} operation is a primitive pivot on a $\pm 1/2$ entry that lowers $p_S$ by a factor of 2.

\paragraph{Look-ahead.} If no cash-in operation is available, we \textit{look-ahead} for a free move that creates a cash-in entry. Such a free move can be found by solving Eq.~\eqref{a_kl} setting $a'_{kl}=\pm1$ for each non-integer entry $M_{kl}$, starting from the entry with the smallest $|a_{kl}|$. When $a'_{kl}=\pm1$, we have
\begin{equation}
    M_{kj}M_{il} = \varepsilon \frac{(a_{kl} \mp 1)}{2} \,,
\end{equation}
so for each non-integer entry, we need to find two entries of $M$ satisfying this product. 
Each solution is a free move that turns $M_{kl}$ into $\pm 1/2$, so a cash-in becomes available right after such a free move. We collect the look-ahead solutions over all non-integer entries in $M$ and take the one whose cash-in gives the smallest $O_{\max}$. If there is no solution, then no cash-in can be reached with a single free move. We then look two steps ahead: we apply the free moves of $M$ starting from the ones that reduce the metrics Eq.~\eqref{min|a|} the most. On each resulting matrix, we apply the look-ahead and take the one whose cash-in gives the smallest $O_{\max}$. If none of the free moves leads to a solution, we turn to the walk.

\paragraph{Walk.} When the look-ahead step fails, we search for a cash-in with the \textit{walk} step: a sequence of free moves, which keeps $p_S$ fixed while changing the entries of $M$. 
Since a cash-in requires an entry with $|a_{kl}|=1$, the walk aims to decrease $\text{min}_{\text{odd}}$ over the non-integer entries. 
At each step, the depth-one walk applies the free move that gives the smallest $\text{min}_{\text {odd}}$, using $\text{abs}_{\text{odd}}$ to decide between moves with the same $\text{min}_{\text{ odd}}$. It stops when no free move improves these scores.
The depth-two walk scores pairs of free moves, so it can accept a first move that does not decrease $\text{min}_{\text{odd}}$ but makes a better second move available. It stops if no pair lowers $\text{min}_{\text{odd}}$.
The beam search walk predicts $\text{min}_{\text{odd}}$ for every free move and keeps the $32$ resulting matrices with the smallest $\text{min}_{\text{odd}}$. On each kept matrix, it first runs the one-step look-ahead to check whether a single free move already gives a cash-in. If not, it predicts $\text{min}_{\text{odd}}$ for every free move of the kept matrices and again keeps only the best $32$ resulting matrices. These steps are repeated until a cash-in is found or the time limit is reached. 

One cycle of the algorithm applies these steps in order from the lowest computational cost to the highest: cash-in, look-ahead, depth-one walk, depth-two walk, and beam search walk. As soon as one of them lowers $p_S$ or $\text{min}_{\text{odd}}$, we start again from the beginning, until $p_S=1$. The algorithm is designed only to reach an integer basis by clearing out denominators of 2. Apart from the use of $O_{\max}$ to choose between cash-ins, it does not control the second-stage objectives, so the integer basis it finds can be poor in all of them.

\section{Results for three-point form factors}
\label{sec:results}
For the frontspace, we have been able to make $M\in\mathbb{Z}$ for weights up to 7. 
At weight 7, this refers to the 538-dimensional space. We have not repeated the search for the 519-dimensional space of table~\ref{tab:FFfrontspace}.
Table~\ref{tab:FFfrontObj} shows values for the objectives for our current solutions.  

\renewcommand{\arraystretch}{1.25}
\begin{table}[!h]
\centering
\begin{tabular}[t]{c c c c c c c}
\hline\hline
weight $w$ & $n_d^{(w)}\times n_i^{(w)}$ & $O_\text{non-zero}$ & $O_{M,1}$ & $O_{M,2}$ & $O_{\max}$ & $O_a$
\\ \hline\hline
1  & 0\,$\times$\,0 & 0 & 0 & 0 & 0 & 0
\\ \hline
2 & 6\,$\times$\,6 & 6 & 6 & 6 & 1 & 3
\\ \hline
3 & 15\,$\times$\,15 & 42 & 51 & 69 & 2 & 9 
\\ \hline
4 & 39\,$\times$\,39 & 294 & 539 & 1371 & 7 & 23
\\ \hline
5 & 88\,$\times$\,96 & 1155 & 3103 & 14137 & 15 & 57
\\ \hline
6 & 202\,$\times$\,221 & 10007 & 36212 & 315832 & 65 & 123
\\ \hline
7 & 440\,$\times$\,502 & 68146 & 1755917 &  185293749 & 768 & 285
\\ \hline\hline
\end{tabular}
\caption{Values of the objectives  \eqref{O_nz}, \eqref{O_M},  \eqref{O_max}, and \eqref{O_a} for our current ``best'' solutions for $M$, for the frontspace at weight $w\leq7$. $M$ has dimension $n_d^{(w)}\times n_i^{(w)}$. }
\label{tab:FFfrontObj}
\end{table}
For the ${\rm tr}\phi^2$ backspace, we have integer solutions up to weight 
10, as shown in table~\ref{tab:FFback2Obj}. 
At weights 9 and 10, these refer to the 490- and 854-dimensional spaces. We have not repeated the search for the 487- and 839-dimensional spaces of table~\ref{tab:FFbackspace}.
For the ${\rm tr}\phi^3$ backspace, we have integer solutions up to weight 8, as shown in table~\ref{tab:FFback3Obj}.

%
\renewcommand{\arraystretch}{1.25}
\begin{table}[!t]
\centering
\begin{tabular}[t]{c c c c c c c}
\hline\hline
weight $w$ & $n_d^{(w)}\times n_i^{(w)}$ & $O_\text{non-zero}$ & $O_{M,1}$ & $O_{M,2}$ & $O_{\max}$ & $O_a$
\\ \hline\hline
1  & 0\,$\times$\,0 & 0 & 0 & 0 & 0 & 0
\\ \hline
2 & 3\,$\times$\,3 & 3 & 3 & 3 & 1 & 3
\\ \hline
3 & 6\,$\times$\,6 & 
12 & 
12 & 
12 & 1 & 0 
\\ \hline
4 & 12\,$\times$\,18 & 44 & 48 & 56 & 2 & 6
\\ \hline
5 & 39\,$\times$\,36 & 169 & 253 & 457 & 4 & 9
\\ \hline
6 & 74\,$\times$\,73 & 576 & 1344 & 4524 & 8 & 22
\\ \hline
7 & 156\,$\times$\,137 & 2478 & 11121 & 99791 & 40 & 39
\\ \hline
8 & 288\,$\times$\,258 & 8812 & 67756 & 1460942 & 108 & 
118
 \\ \hline
 9 & 613\,$\times$\,449 & 50063 & 1403569 & 223149833 & 1168 & 216
 \\ \hline
 10 & 1118\,$\times$\,809 & 317925 & $5.70\times10^{12}$   & $2.58\times10^{21}$   & $3.73\times10^{9}$   & 373
\\ \hline\hline
\end{tabular}
\caption{Same as table~\ref{tab:FFfrontObj} but for the ${\rm tr} \phi^2$ backspace.}
\label{tab:FFback2Obj}
\end{table}

\renewcommand{\arraystretch}{1.25}
\begin{table}[!t]
\centering
\begin{tabular}[t]{c c c c c c c}
\hline\hline
weight $w$ & $n_d^{(w)}\times n_i^{(w)}$ & $O_\text{non-zero}$ & $O_{M,1}$ & $O_{M,2}$ & $O_{\max}$ & $O_a$
\\ \hline\hline
1  & 1\,$\times$\,2 & 2 & 2 & 2 & 1 & 2
\\ \hline
2 & 4\,$\times$\,6 & 12 & 12 & 12 & 1 & 3
\\ \hline
3 & 11\,$\times$\,13 & 31 & 31 & 31 & 1 & 7 
\\ \hline
4 & 21\,$\times$\,29 & 131 & 195 & 371 & 4 & 17
\\ \hline
5 & 64\,$\times$\,57 & 773 & 1411 & 3487 & 6 & 32
\\ \hline
6 & 123\,$\times$\,112 & 3842 & 13313 & 81155 & 22 & 61
\\ \hline
7 & 250\,$\times$\,206 & 17511 & 84210 & 912288 & 60 & 110
\\ \hline
8  & 463\,$\times$\,375  & 53661  & 857934 & 55850294 & 371 & 205
\\ \hline\hline
\end{tabular}
\caption{Same as table~\ref{tab:FFfrontObj} but for the ${\rm tr} \phi^3$ backspace.}
\label{tab:FFback3Obj}
\end{table}

The search for those better bases using the algorithms described in the previous section happened in two stages. 

In the integer restoration stage, the greedy pivot search and cycling repair are sufficient for low weight, so we use this approach first. The cycling repair is often successful in escaping the local minima that the greedy approaches get stuck in. Most of the first integer bases (before the second stage) for tables~\ref{tab:FFfrontObj}--\ref{tab:FFback3Obj} came from the greedy pivot search alone. The $k$-swap search could in principle clear all denominators in a single move, but in practice it is limited to lower weights because the computational cost grows combinatorially. 
At higher weights, the cycling repair gave the first integer bases for the $\tr \phi^3$ weight-$7$ backspace. 
For the $\tr \phi^3$ weight-$8$ backspace, 
it was hard for cycling repair to remove the persistent denominators of $2$ in $M$. Hence, we used the Cash-in, Look-ahead, and Walk algorithm to remove them, completing the integer basis search.  We also reached integer bases for the unsaturated $\tr \phi^2$ weight-$9$ and weight-$10$ backspaces by cycling repair and the Cash-in, Look-ahead, and Walk algorithm, respectively. 

In the second stage, we started from integer bases and lowered the objectives $O_\text{non-zero}$, $O_{M,1}$, $O_{M,2}$, $O_{\max}$, and $O_a$ using only moves that keep every entry of $M$ an integer. The algorithms used here are the greedy pivot search with free moves and the cycling explore with $k$-swap moves with $|\det K| = 1$ and $k \le 4$. Most of the improved integer bases in tables~\ref{tab:FFfrontObj}--\ref{tab:FFback3Obj} came from the greedy pivot search. Some of the bases at higher weights, such as the weight-$7$ frontspace basis, came from the combined effort of the greedy pivot search and cycling explore.  

\subsection{Practical Gains}

To illustrate the improvement over the older bases used, we look at the $\tr \phi^2$ backspace at weight $8$. First, all $31\,664$ non-integer entries of $M$ were eliminated. Furthermore, 54 nonzero relations are traded for zero relations, $(n_d,n_0)=(342,309)\to(288,363)$, while $O_{\mathrm{non\text{-}zero}}$ decreases from $34\,818$ to $8\,812$ and $O_{\max}$ from $5.05\times 10^4$ to $108$.

To assess how these improvements translate into practical gains, we compared the time needed to generate and solve the linear system for the sewing matrix $c^{(w,2L-w)}$  in the new bases and in the previous ones. At $L=5$ the two are similar, at $L=6$ the new bases are faster by about a factor of 3, and at $L=7$ by a factor of 6 (48 minutes instead of almost 5 hours for $(L,w,2L-w)=(7,6,8)$), with peak memory reduced by a similar factor.
 These numbers are only indicative as they depend strongly on the computing resources and on the linear solver; we used a version of {\tt SparseRREF}~\cite{SparseRREF}.
This gain comes mainly from the sparsity of $M$ and the small size of its entries rather than from integrality itself.  
Integrality should matter more at higher loop orders, where the linear systems are first solved modulo primes. The solution over the rationals $\mathbb{Q}$ is then reconstructed from its images modulo several primes. An integer solution needs fewer primes than a rational one of the same size, especially if the denominators are large.  In the nine-loop computation of ref.~\cite{Cosmic9}, for instance, the sewing matrix of the ${\rm tr}\phi^2$ form factor has rational entries, with denominators up to $2^{14}$, and was reconstructed from three 31-bit primes.
If one does not insist on integrality, sparsity and solving time can be improved much further by organizing the bootstrap in terms of irreducible representations of the dihedral group and related techniques~\cite{HeIrreps}.

The result bases are provided in the repository 
\href{https://github.com/AIAmplitudes/amplitude-good-bases}{\faGithub~\texttt{AIAmplitudes/amplitude-good-bases}}
~\cite{GoodBasisRepo}.  
This repository may be updated as improved bases are found and the bases described here correspond to the folder \texttt{Reference}.

\section{Conclusions}
\label{sec:conclusions}

The function spaces entering the bootstrap grow quickly with the weight, and working with them efficiently calls for a compact representation of their bases.  In this paper we formulated the bootstrap of the three-point form factors in terms of restrictive bases, \textit{i.e.}~lists of independent strings together with the relations obeyed by the remaining ones, and of their dual permissive bases.  In this formulation the sewing matrix is a subset of the coefficients of the symbol, and is therefore integer-valued whenever the symbol is.  
All the remaining information is carried, at each weight, by a three-index tensor relating the bases at consecutive weights, whose nontrivial part is a matrix $M$ expressing the dependent strings in terms of the independent ones.

We developed algorithms that improve the bases by changing the choice of independent strings.  The optimization proceeds in two stages.  In the first stage, $M$ is made integer.  We showed that this is possible if and only if one of the maximal minors of the integer matrix built from $M$ in section~\ref{sec:MDIsystem} attains the greatest common divisor of all of them, and we formalized the proof in Lean~4.  The ratio of the minor of a given basis to this divisor, its deficiency, measures how far that basis is from integrality.  In the second stage, moves that preserve integrality make $M$ sparser and its entries smaller, so that each equation has fewer terms and smaller coefficients.
In practice, a greedy search over pivots produced most of the integer bases and most of their subsequent improvements.  
More elaborate algorithms were needed only at the highest weights: cycling repair, which alternates greedy descents with kicks, for 
the ${\rm tr}\phi^2$ backspace at weight 9 (unsaturated)
and the ${\rm tr}\phi^3$ backspace at weight 7. The Cash-in, Look-ahead, and Walk algorithm, guided by the deficiency, was used to remove the last denominators of 2 at weights 10 (unsaturated) and 8, respectively.  In the second stage, cycling explore, which rotates the priority among the objectives, contributed to the improvements at the higher weights.  Searches that look further ahead were too costly for large matrices: the $k$-swap search could only be used at low weights, and Monte Carlo tree search was not practical.
  Altogether, we obtained integer $M$ for the frontspace through weight 7, and for the ${\rm tr}\phi^2$ and ${\rm tr}\phi^3$ backspaces through weights 10 and 8, respectively.  
The new bases bring a moderate gain in the time and memory needed to generate and solve the linear system for the sewing matrix, compared with the previous ones.

The main feature of the bases constructed in this paper is the integrality of the whole system: the matrices $M$ and the sewing matrix are integer-valued, and no denominator appears at any step.  The bootstrap thus takes the form of a system of linear Diophantine equations, with integer unknowns and integer coefficients. Most practical algorithms for solving large linear algebra systems work modulo prime numbers. Knowing that the solution is all integers saves effort in rational reconstruction:  An integer solution can be reconstructed from fewer modular images than a rational one of the same size.  If one had a linear equation solver that worked directly over the integers, one could exploit the integrality further. 
An integer matrix $M$ could be reached at every weight where the search was completed, which supports the conjecture of section~\ref{sec:intro}, that in a suitable basis all relations between dependent and independent strings have only integer entries, although it does not prove it.

Going to higher loops requires bases at higher weights, where the search for all-integer matrices $M$ becomes increasingly costly.  Making it more efficient is the main challenge ahead. Even if complete integrality has to be abandoned at the highest weights, the algorithms can still be used to make $M$ sparse and remove larger primes from denominators.  More generally, the methods developed here are not specific to the three-point form factors.  They apply to other amplitudes and form factors, and they are complementary to other recent approaches, such as the organization of the bootstrap in terms of irreducible representations~\cite{HeIrreps}.  Applying our optimization methods within that framework should bring further gains, although probably at the expense of integrality, since a basis adapted to the dihedral symmetry is in general not an integer one.  We leave this combination of methods, and its application to higher loop orders, to a future publication.

\section*{Acknowledgments}

We thank Ben Hollering, Artyom Lisitsyn and Lizzie Pratt for useful discussions. We also thank Song He, Jirong Jing and Xiang Li for coordinating submission with their related work~\cite{HeIrreps}.  This research was supported in part by the U.S. Department of Energy (DOE) under Award No.~DE-FOA-0002705, KA/OR55/22 (AIHEP). 
LD is additionally supported by the U.S. Department of Energy Award No.~DE-AC02-76SF00515. 
MW was supported by the research grant 00025445 from Villum Fonden as well as by the Sapere Aude: DFF-Starting Grant 4251-00029B. We used Claude, ChatGPT and Antigravity to assist with code development and manuscript preparation.

\appendix

\section{Integer restorability theorem}
\label{appendix: theorem}

Below we provide a criterion for whether a matrix $M$ can have an integer basis at all.  The criterion is formulated in terms of the determinants of the square submatrices of an integer matrix.

Given the relation in Eq.~\eqref{DMI} with rational entries of $M$, we can put the basis elements in the following form:
\begin{equation}
\label{GDI}
    G = \begin{pmatrix}
      \mathds{1}_{n_i} \\
      M \\
  \end{pmatrix} \in \mathbb{Q}^{(n_i+n_d)\times n_i}
   \quad \mathrm{where} \quad
   \begin{pmatrix}
       I \\ 
       D
   \end{pmatrix} = G  I
\end{equation}
where $\mathds{1}_{n_i} $ is an $n_i \times n_i$ identity matrix. We can further choose $s$ such that it clears all denominators in $M$:
\begin{equation}
    G_{\mathrm{int}} = \begin{pmatrix}
        s \mathds{1}_{n_i} \\
        sM 
    \end{pmatrix} = \begin{pmatrix}
        g_1 \\
        \vdots \\
        g_{n_i+n_d}
    \end{pmatrix} \in \mathbb{Z}^{(n_i+n_d)\times n_i}
\end{equation}
Finding a basis with pivots corresponds to selecting a subset $S \subseteq \{1,..., n_i+n_d\}$ with $|S|=n_i$ of rows of $G_{\mathrm{int}}$, or equivalently $G$, that represents the new basis. The rows of $G_{\mathrm{int}}$ generate a full-rank integer lattice $L$ and the subset $S$ of rows generates a smaller integer lattice $L_S$. 
\begin{equation}
\label{L_def}
    L = \left\{ \sum_{j=1}^{n_i+n_d} n_j \cdot g_j \ \middle| \ n_j \in \mathbb{Z}, \ g_j \in \mathbb{Z}^{n_i}  \right\}
\end{equation}
\begin{equation}
    L_S = \left\{ \sum_{k \in S}
    n_k \cdot g_k \ \middle| \ n_k \in \mathbb{Z}, \ g_k \in \mathbb{Z}^{n_i}  \right\}
\end{equation}

\begin{definition}
The index of the sublattice $L$ in $\mathbb{Z}^{n_i}$, denoted as $\left[ \mathbb{Z}^{n_i}:L \right]$, is the number of cosets of $L$ in $\mathbb{Z}^{n_i}$. 
\end{definition}

\begin{definition}[Determinantal divisor]
The \emph{top determinantal divisor} $\Delta_{n_i}$ of $G_{\mathrm{int}}$ is the
non-negative greatest common divisor (gcd) of all $n_i \times n_i$ minors of
$G_{\mathrm{int}}$.
\end{definition}

\begin{definition}[Smith normal form]
Let $A$ be an $(n_i+n_d)\times n_i$ integer matrix. A \emph{Smith normal form} of $A$
is a factorization
\[
P\,A\,Q =
\begin{pmatrix}
0      & 0      & \cdots & 0      \\
\vdots & \vdots &        & \vdots \\
0      & 0      & \cdots & 0
\\
d_1    & 0      & \cdots & 0      \\
0      & d_2    & \cdots & 0      \\
\vdots & \vdots & \ddots & \vdots \\
0      & 0      & \cdots & d_{n_i}    
\end{pmatrix},
\]
where $P$ and $Q$ are integer matrices of sizes $(n_i+n_d)\times(n_i+n_d)$ and
$n_i \times n_i$ with integer inverses (equivalently $\det P, \det Q = \pm 1$),
and $d_1, \dots, d_{n_i} \ge 0$.
\end{definition}

\begin{theorem}[Existence of Smith normal form]
\label{thm:snf}
Every integer matrix has a Smith normal form \cite{dummit2004abstract}.
\end{theorem}

\begin{lemma}
\label{index=det}
Let $|S| = n_i$ with $\det(G_{\mathrm{int}})_S \neq 0$. The index of the sublattice $L_S$ in $\mathbb{Z}^{n_i}$ is equal to the absolute value of the determinant of the matrix $(G_{\mathrm{int}})_S$
\begin{equation}
    \left[ \mathbb{Z}^{n_i} : L_S \right] = \left| \det(G_{\mathrm{int}})_S \right|
\end{equation}
\end{lemma}

\begin{proof}
By theorem~\ref{thm:snf}, there exists $D = P (G_{\mathrm{int}})_S Q$ with
$P, Q$ integer matrices with integer inverses (so $\det P, \det Q = \pm 1$)
and $D = \mathrm{diag}(d_1, \dots, d_{n_i})$. Then
\begin{equation}
    \lvert \det (G_{\mathrm{int}})_S \rvert = \lvert \det D\rvert = d_1 \cdots d_{n_i} 
\end{equation}
and all $d_j \neq 0$ since $\det (G_{\mathrm{int}})_S \ne 0$.

Since $(G_{\mathrm{int}})_S = P^{-1} D Q^{-1}$ and $P^{-1}$ is invertible over $\mathbb{Z}$, $L_S$ is spanned by rows of $(G_{\mathrm{int}})_S$ and also by rows of $(D Q^{-1})$. At the same time, $(D Q^{-1})$ is spanned by $d_1 q_1, \dots, d_{n_i} q_{n_i}$ where rows $q_j$ of $Q^{-1}$ form a basis of $\mathbb{Z}^{n_i}$. Hence, 
\begin{equation}
    \mathbb{Z}^{n_i} / L_S \cong \mathbb{Z}/d_1\mathbb{Z} \times \cdots \times \mathbb{Z}/d_{n_i}\mathbb{Z} \ \ ,
    \ \ 
    [\mathbb{Z}^{n_i} : L_S] = d_1 \cdots d_{n_i} = \lvert \det (G_{\mathrm{int}})_S \rvert .  \qedhere
\end{equation}
\end{proof}

\begin{lemma}
\label{index=Delta}
The index of the sublattice $L$ in $\mathbb{Z}^{n_i}$ is equal to the top determinantal divisor of the matrix $G_{\mathrm{int}}$, 
\begin{equation}
    \left[ \mathbb{Z}^{n_i} : L \right] = \Delta_{n_i}(G_{\mathrm{int}})
\end{equation}
\end{lemma}

\begin{proof}
$(\leq)$ Let $|S|=n_i$ with $\det(G_{\mathrm{int}})_S\neq0$. Then $L_S \subseteq L$, so by multiplicativity of index and lemma~\ref{index=det}
\begin{equation}
    \left[ \mathbb{Z}^{n_i} : L_S\right] = \left[ \mathbb{Z}^{n_i} : L \right] \left[ L : L_S \right] = \left| \det(G_{\mathrm{int}})_S \right|
\end{equation}
$\left[ \mathbb{Z}^{n_i} : L \right]$ therefore divides $\left| \det(G_{\mathrm{int}})_S \right|$ for every such $S$, and trivially for every $S$ whose minor vanishes. Thus the index divides the gcd of all the minors
\begin{equation}
    \left[ \mathbb{Z}^{n_i} : L \right] \mid \Delta_{n_i}(G_{\mathrm{int}})
\end{equation}

$(\geq)$ First, $L$ has finite index in $\mathbb{Z}^{n_i}$. By Eq.~\eqref{L_def}, $L$ contains all integer linear combinations of rows of $G_{\rm int}$. The rows of $s \mathds{1}_{n_i}$ are $s e_1,\dots,s e_{n_i}$, where $e_1,\dots,e_{n_i}$ are basis vectors of $\mathbb{Z}^{n_i}$, so $s\mathbb{Z}^{n_i}\subseteq L$ and $\left[\mathbb{Z}^{n_i}:L\right]$ divides $\left[\mathbb{Z}^{n_i}:s\mathbb{Z}^{n_i}\right]=s^{n_i}$. In particular, $[\mathbb{Z}^{n_i}:L]\neq 0$. Every subgroup of $\mathbb{Z}^{n_i}$ is a free abelian group of rank at most $n_i$, and $L$ contains the $n_i$ linearly independent vectors $se_1,\dots,se_{n_i}$, so $L$ has rank exactly $n_i$ and a basis $b_1,\dots,b_{n_i}$. Let $B$ be the $n_i\times n_i$ matrix with rows $b_k$. Its rows are linearly independent, so $\det B\neq 0$, and the same argument as in lemma~\ref{index=det}, applied to $B$, gives
\begin{equation}
    \left[\mathbb{Z}^{n_i}:L\right] = \left|\det B\right| .
\end{equation}
Each $b_k$ lies in $L$, so it is an integer combination of the rows of
$G_{\mathrm{int}}$,
\begin{equation}
    b_k = \sum_{j=1}^{n_i+n_d} C_{kj}\, g_j \,, \qquad
    B = C\, G_{\mathrm{int}} \,, \qquad
    C\in\mathbb{Z}^{n_i\times(n_i+n_d)} .
\end{equation}
Since the determinant is multilinear in the rows, we can write $\det B$ in Cauchy-Binet form:
\begin{equation}
    \det B = \sum_{\varphi} \Big(\prod_{k=1}^{n_i} C_{k\,\varphi(k)}\Big)
    \det\begin{pmatrix} g_{\varphi(1)} \\ \vdots \\ g_{\varphi(n_i)} \end{pmatrix} ,
\end{equation}
where $\varphi$ runs over all maps
$\{1,\dots,n_i\}\to\{1,\dots,n_i+n_d\}$. If $\varphi$ is not injective, the
matrix on the right has two equal rows and its determinant vanishes.
Otherwise its rows are those of $(G_{\mathrm{int}})_S$ with
$S=\varphi(\{1,\dots,n_i\})$, up to a reordering, so its determinant is
$\pm\det(G_{\mathrm{int}})_S$. In both cases $\Delta_{n_i}(G_{\mathrm{int}})$
divides it. Hence $\Delta_{n_i}(G_{\mathrm{int}})$ divides $\det B$, i.e.
\begin{equation}
    \Delta_{n_i}(G_{\mathrm{int}}) \mid \left[\mathbb{Z}^{n_i}:L\right] .
\end{equation}
Both quantities are positive integers that divide each other, so
$\left[\mathbb{Z}^{n_i}:L\right]=\Delta_{n_i}(G_{\mathrm{int}})$.

\end{proof}

\begin{theorem}
\label{integer-exist}
An integer basis exists for the rational matrix $M$ if and only if there exists a subset $S$ such that 
$$\left| \det\left(G_{\mathrm{int}}\right)_S \right| = \Delta_{n_i}\left(G_{\mathrm{int}}\right)$$
where $\Delta_{n_i}$ is the top determinantal divisor defined as $$\Delta_{n_i}(G_{\mathrm{int}}) =\mathrm{gcd}\left\{ \left| \det H \right|: H \ \mathrm{is \ an} \ n_i\times n_i \ \mathrm{submatrix \ of }\ G_\mathrm{int} \right\}$$

\end{theorem}

\begin{proof}
Let $S$ be a basis, i.e.\ $|S|=n_i$ and $\det(G_{\mathrm{int}})_S\neq0$. The transformed matrix $M_S$ by pivots can be defined as 
\begin{equation}
\label{M=GG-1}
    M_S = (G_{\mathrm{int}})_{S^c}  (G_{\mathrm{int}})^{-1}_S
\end{equation}
where $(G_{\mathrm{int}})_{S^c}$ means the complementary rows of $G_{\mathrm{int}}$. The entries of this transformed matrix are integral exactly when every row of $G_{\mathrm{int}}$ lies in the integer span of the rows indexed by $S$, since the row of $M_S$ labeled by $k\notin S$ holds the unique coefficients of $g_k$ in the rows of $S$, namely $L = L_S$.

We start with the forward direction. The multiplicativity of lattice index and $L_S \subseteq L \subseteq \mathbb{Z}^{n_i}$ indicate 
\begin{equation}
    \left[ \mathbb{Z}^{n_i} : L_S \right] = \left[ \mathbb{Z}^{n_i} : L \right] \left[ L: L_S \right] 
\end{equation}
By lemma~\ref{index=det},
\begin{equation}
    \left[ \mathbb{Z}^{n_i} : L_S \right] = |\det(G_{\mathrm{int}})_S|
\end{equation}
and by lemma~\ref{index=Delta}, $\left[\mathbb{Z}^{n_i}:L\right]=\Delta_{n_i}(G_{\mathrm{int}})$. Hence
\begin{equation}
\label{detDeltaIndex}
\left|\det(G_{\mathrm{int}})_S\right| = \Delta_{n_i}(G_{\mathrm{int}})\left[L:L_S\right] .
\end{equation}
If $M_S$ is integer, then $L_S=L$, so $\left[L:L_S\right]=1$ and Eq.~\eqref{detDeltaIndex} gives $\left|\det(G_{\mathrm{int}})_S\right|=\Delta_{n_i}(G_{\mathrm{int}})$.

For the reverse direction, suppose there exists a subset $S$ such that $\left|\det(G_{\mathrm{int}})_S\right|=\Delta_{n_i}(G_{\mathrm{int}})$. Since $\Delta_{n_i}(G_{\mathrm{int}})=\left[\mathbb{Z}^{n_i}:L\right]\neq0$, we have $\det(G_{\mathrm{int}})_S\neq0$, so $S$ is a valid basis. Cancelling $\Delta_{n_i}(G_{\mathrm{int}})$ in Eq.~\eqref{detDeltaIndex} gives $\left[L:L_S\right]=1$, i.e.\ $L_S=L$, so $M_S$ is integer. 
Since $\det(G_{\mathrm{int}})_S\neq0$, this basis can be reached from the initial basis, the rows of $s\mathds{1}_{n_i}$, by a single $k$-swap move that exchanges the $k$ independent strings not in $S$ for the $k$ dependent strings in $S$, as described in section~\ref{sec:MDIsystem}.

\end{proof}

A shorter proof of theorem~\ref{integer-exist} follows directly from Cramer's rule and properties of determinants. We present the integer lattice proof above because it gives a geometric interpretation: an integer basis exists exactly when the rows $S$ generate the full lattice. The integer lattice proof has been formalized in Lean~4 using an agentic AI workflow and the formalization is provided as an ancillary file.

\bibliographystyle{JHEP}
\bibliography{refs}

\end{document}